\documentclass[aps,prd,reprint,superscriptaddress,nofootinbib,floatfix,showkeys]{revtex4-2}

\usepackage{amsmath,amssymb,amsfonts,bm}
\usepackage{graphicx}
\usepackage{booktabs}
\usepackage{multirow}
\usepackage{xcolor}
\usepackage{hyperref}
\hypersetup{hidelinks}
\graphicspath{{figures/}}

\newcommand{\dd}{\mathrm{d}}
\newcommand{\ceffyl}{\texttt{ceffyl}}

\begin{document}

\title{Train Once, Refit Many: Free-Spectrum Normalizing Flows for
Rapid Multi-Model Inference of Stochastic Gravitational-Wave Backgrounds
with Pulsar Timing Arrays}

\author{Junrong Lai}
\affiliation{Department of Astronomy, Key Laboratory of Astroparticle Physics
of Yunnan Province, School of Physics and Astronomy, Yunnan University,
No.~2 Cuihu North Road, Kunming 650091, China}

\author{Changhong Li}
\email{changhongli@ynu.edu.cn}
\affiliation{Department of Astronomy, Key Laboratory of Astroparticle Physics
of Yunnan Province, School of Physics and Astronomy, Yunnan University,
No.~2 Cuihu North Road, Kunming 650091, China}

\date{\today}

\begin{abstract}
Bayesian comparison of nanohertz stochastic gravitational-wave backgrounds
(SGWBs) becomes expensive when each astrophysical or cosmological spectrum
requires an independent inference calculation. Our previous pulsar-timing-array
(PTA) normalizing-flow analysis accelerated model-specific inference, but its
SGWB parameter block was tied to a fixed two-parameter spectral interface.
Here we generalize that implementation to configurable multi-parameter spectra
and use it to train a single 30-bin free-spectrum flow. For a ten-pulsar
subset of the NANOGrav 15-year wideband data, the flow jointly infers 30 SGWB
amplitudes and 20 intrinsic red-noise parameters. The resulting 30
frequency-bin posteriors are converted with \ceffyl\ into a factorized
spectral likelihood and refitted to canonical supermassive-black-hole-binary,
power-law, scalar-induced-gravitational-wave, and first-order-phase-transition
spectra without model-specific retraining. The free-spectrum flow yields a
mean binwise Hellinger distance of $\overline{H}_{\rm 10P} = 0.2569$ ($\simeq 0.26$)
from the corresponding ten-pulsar MCMC result. The subsequent refits retain
the principal posterior structures and the broad weak-evidence landscape
obtained from ten-pulsar MCMC-seeded free-spectrum refits. Over the tested
range, the 30-parameter free spectrum exhibits nearly the same measured
per-epoch scaling with residual count as a two-parameter power law. This
train-once, refit-many strategy makes the expensive learned spectral
inference reusable across compatible SGWB models.

\end{abstract}


\maketitle

\section{Introduction}
\label{sec:introduction}

Pulsar timing arrays (PTAs) probe gravitational waves at nanohertz
frequencies through correlated fluctuations in millisecond-pulsar timing
residuals \cite{Hellings:1983fr}. Recent NANOGrav, EPTA, PPTA, IPTA, and CPTA
analyses have reported strong evidence for a common low-frequency process
\cite{NANOGrav:2023hde,EPTA:2023fyk,Zic:2023gta,IPTADR2,Xu:2023wog} and
spatial correlations consistent with an isotropic gravitational-wave
background
\cite{NANOGrav:2023gor,EPTA:2023fyk,Reardon:2023gzh,Antoniadis:2022pcn,Xu:2023wog}.
The next major task is to determine the physical origin of this signal
\cite{Ellis:2023oxs,Caprini:2018mtu,NANOGrav:2023hvm}.

Candidate sources include inspiraling supermassive black-hole binaries
(SMBHBs) \cite{Quinlan:1996vp,Phinney:2001di,NANOGrav:2015aud,Sampson:2015ada}
as well as early-Universe mechanisms such as cosmic strings
\cite{Chang:2021afa,Auclair:2019wcv,Buchmuller:2021mbb,Gouttenoire:2019kij},
domain walls \cite{Zhou:2020ojf,Hiramatsu:2013qaa,Kadota:2015dza,Bian:2022qbh},
first-order phase transitions (FOPTs)
\cite{Caprini:2015zlo,Hirose:2023bvl,Zhou:2020ojf}, scalar-induced
gravitational waves (SIGWs)
\cite{Cai:2018dig,Adshead:2021hnm,Yuan:2020iwf,Ferrante:2022mui},
inflationary gravitational waves
\cite{1974ZhETF..67..825G,1979JETPL..30..682S,1982PhLB..115..189R,1983PhLB..125..445F,1984NuPhB.244..541A,Caprini:2018mtu,NANOGrav:2023hvm,Li:2024oru},
and bouncing cosmologies
\cite{Li:2024oru,Li:2024dce,Lai:2025efh,Li:2025mxj,Li:2025bie}, alongside
phenomenological power-law (PL) spectra \cite{Hobbs:2009yn,Goncharov:2020krd}.
Because these spectra can be partially degenerate over the finite PTA band,
source characterization requires repeated parameter inference and Bayesian
model comparison \cite{Caprini:2018mtu,NANOGrav:2023hvm}, whose computational
cost grows with every additional hypothesis analyzed via high-dimensional
MCMC sampling.

Machine-learning approaches, particularly normalizing flows (NFs) and
simulation-based inference, have recently accelerated gravitational-wave
parameter estimation and evidence evaluation
\cite{Wouters:2025csq,Dax:2024mcn,Gupte:2024jfe,Kolmus:2024scm,Hu:2024lrj,Wouters:2024oxj,Srinivasan:2024uax,Mould:2025dts,Pacilio:2024qcq,McGinn:2024nkd,Cuoco:2024cdk,Lemke:2026gxj,Alvey:2026ogj,Laal:2024trp}.
In our previous PTA study \cite{Lai:2025xov}, building on related neural
posterior, variational, and flow-assisted PTA frameworks
\cite{Shih:2023jme,Vallisneri:2024xfk,Villa:2025ofq,PTAflow,Wright:2026lwu}, we showed that
conditional normalizing flows can substantially accelerate SGWB inference and
model comparison. However, our earlier implementation used a fixed
two-parameter SGWB interface, so changing the source parameterization
required generating a new simulation set and training a new model-specific
flow.

This paper makes two connected advances. First, we generalize the PTA
normalizing-flow implementation so that the SGWB parameter dimension, prior
bounds, preprocessing, and output target are configured dynamically for
flexible spectral models, supporting one-, two-, three-, four-, and
30-parameter SGWB representations. Second, we train the 30-parameter free
spectrum \cite{Taylor:2012wv,Lentati:2012xb} once and reuse its 30
frequency-resolved marginal posteriors for rapid low-dimensional physical
refits with \ceffyl\
\cite{Lamb:2023jls,ceffyl,the_nanograv_collaboration_2023_10344086}.
The enabling development is flexible multi-parameter NF inference; the
train-once result is its use as a reusable spectral layer.

More specifically, we promote the free spectrum from an end-product of the
analysis to a \emph{reusable intermediate representation} learned via
simulation-based neural inference. The central idea is to separate the
inference problem into two stages:
\begin{equation}
\boxed{
\begin{aligned}
D
&\xrightarrow[\text{train once}]
{\mathrm{free\mbox{-}spectrum\ inference}}
\mathcal{S}_{\rm FS}(D),
\\
\mathcal{S}_{\rm FS}(D)
&\xrightarrow[\text{refit many}]
{\mathrm{physical\ spectra}}
\left\{
p(\boldsymbol{\vartheta}_{\mathcal M}\mid D,\mathcal M)
\right\}_{\mathcal M},
\end{aligned}
}
\label{eq:intro_train_once}
\end{equation}
where $\mathcal{S}_{\rm FS}(D)$ denotes the learned free-spectrum
representation extracted from the PTA data $D$, and $\boldsymbol{\vartheta}_{\mathcal M}$ denotes the source parameters of a candidate physical model $\mathcal M$. The expensive first stage is shared by all subsequently
tested source hypotheses, while the second stage consists of comparatively
low-dimensional spectral refits.

We test the method on a ten-pulsar subset of the NANOGrav 15-year wideband
data~\cite{NG15WBZenodo,NANOGrav:2023hde}. The free-spectrum flow jointly
infers 30 SGWB amplitudes and 20 intrinsic red-noise parameters, giving a
50-dimensional target. We validate the learned spectrum against a
corresponding ten-pulsar MCMC analysis, refit SMBHB, power-law, SIGW-box, and
FOPT spectra, compare approximate Bayes factors, and measure the computational
scaling.

The remainder of this paper is organized as follows.
Section~\ref{sec:data_and_paths} summarizes the PTA timing-residual model,
Bayesian targets, and the four inference paths compared in this study.
Section~\ref{sec:method} presents our dynamically configured normalizing-flow
framework and the two-stage train-once, refit-many pipeline.
Section~\ref{sec:fs_validation} validates the learned 30-bin free-spectrum
posterior against ten-pulsar MCMC sampling. Section~\ref{sec:multimodel}
presents the refitted posterior distributions and pairwise Bayes factors for
the SMBHB, power-law, SIGW-box, and FOPT models, Sec.~\ref{sec:runtime}
quantifies the computational scaling, and Sec.~\ref{sec:summary} summarizes our conclusions.

\section{PTA data model and four inference paths}
\label{sec:data_and_paths}

\subsection{Pulsar timing residuals and the SGWB spectrum}
\label{subsec:sgwbspectrum}

Following standard PTA modeling conventions~\cite{Shih:2023jme,Lai:2025xov}, the timing residual of pulsar $I$ ($I = 1, \dots, N_{\rm psr}$) at observing epoch $t$ is decomposed into white noise, intrinsic red noise, and a common SGWB contribution:
\begin{equation}
r_I(t)=r_I^{\rm WN}(t)+r_I^{\rm RN}(t)+r_I^{\rm SGWB}(t).
\label{eq:residual_main}
\end{equation}
From the NANOGrav 15-year (NG15) wideband dataset~\cite{NG15WBZenodo,NANOGrav:2023hde}, we select $N_{\rm psr}=10$ pulsars previously identified as leading contributors to SGWB detection sensitivity~\cite{NANOGrav:2020bcs,Shih:2023jme,Lai:2025xov} (giving $N_{\rm res}=4944$ timing residuals over $T_{\rm obs}\simeq 15.8\,\mathrm{yr}$). The white-noise term is drawn from $r_I^{\rm WN}(t) \sim \mathcal{N}(0, \sigma_I^2)$, with the mean TOA uncertainties $\sigma_I$ listed in Table~\ref{tab:pulsars} of Appendix~\ref{app:simulator}. With the white-noise level fixed by $\sigma_I$, the parameters to be inferred---namely the intrinsic pulsar red-noise nuisance parameters and the SGWB spectral parameters---are encoded in $r_I^{\rm RN}(t)$ and $r_I^{\rm SGWB}(t)$, respectively.

On the discrete Fourier grid $f_k = k/T_{\rm obs}$ ($\Delta f = 1/T_{\rm obs}$),
with $k=1,\ldots,N_f$ ($N_f=14$ for the parametric SGWB simulations and $N_f=30$
for the free-spectrum simulations), the timing residual takes the form
\begin{equation}
r_I(t)
=
r_I^{\rm WN}(t)
+
\sum_{k=1}^{N_f}
\Big[
a_{I,k}\cos(2\pi f_k t)
+
b_{I,k}\sin(2\pi f_k t)
\Big],
\label{eq:app_residual_generic}
\end{equation}
where the zero-mean Gaussian Fourier coefficients satisfy
\begin{equation}
\langle a_{I,k}a_{J,\ell}\rangle
=
\langle b_{I,k}b_{J,\ell}\rangle
=
\delta_{k\ell} S_{IJ}(f_k)\Delta f,
\quad
\langle a_{I,k}b_{J,\ell}\rangle = 0.
\end{equation}
The total one-sided power spectral density (PSD) is the sum of the intrinsic red-noise and SGWB contributions,
\begin{equation}
    S_{IJ}(f) = S_{IJ}^{\rm RN}(f) + S_{IJ}^{\rm SGWB}(f).
\end{equation}
The uncorrelated intrinsic red noise of pulsar $I$,
\begin{equation}
S_{IJ}^{\rm RN}(f)
=
\delta_{IJ}
\frac{A_{{\rm RN},I}^2}{12\pi^2}
\left(\frac{f}{f_{\rm yr}}\right)^{-\gamma_{{\rm RN},I}}
f_{\rm yr}^{-3},
\qquad
f_{\rm yr}=1~{\rm yr}^{-1},
\end{equation}
is parameterized by an amplitude $A_{{\rm RN},I}$ and a spectral index $\gamma_{{\rm RN},I}$. Across the array, the common pulsar red-noise parameter vector is
\begin{equation}
\boldsymbol{\eta}
=
\left\{
\log_{10}A_{{\rm RN},I},
\gamma_{{\rm RN},I}
\right\}_{I=1}^{N_{\rm psr}},
\qquad
\dim\boldsymbol{\eta}=2N_{\rm psr},
\label{eq:noise_vector}
\end{equation}
which is inferred jointly with the SGWB parameters. The spatially correlated SGWB cross-power is
\begin{equation}
S_{IJ}^{\rm SGWB}(f)
=
\Gamma_{IJ}\frac{h_c^2(f)}{12\pi^2 f^3}
=
\Gamma_{IJ}\frac{H_{100}^2}{8\pi^4}\frac{\Omega_{\rm GW}(f)h^2}{f^5},
\end{equation}
where $h_c(f)$ is the characteristic strain, $\Omega_{\rm GW}(f)h^2$ is the fractional gravitational-wave energy-density spectrum, $H_{100}=100\,\mathrm{km\,s^{-1}\,Mpc^{-1}}$, and $\Gamma_{IJ} = \frac{3}{2}x_{IJ}\ln x_{IJ} - \frac{1}{4}x_{IJ} + \frac{1}{2} + \frac{1}{2}\delta_{IJ}$ is the Hellings--Downs correlation factor~\cite{Hellings:1983fr} for sky separation $\zeta_{IJ}$, with $x_{IJ} = (1-\cos\zeta_{IJ})/2$.

\subsection{Bayesian targets}
\label{subsec:bayestargets}

For a specific SGWB source model $\mathcal M$, the spectrum $\Omega_{\rm GW}(f)h^2$ is parameterized by a $d_{\mathcal M}$-dimensional source parameter vector $\boldsymbol{\vartheta}_{\mathcal M}$ ($\dim\boldsymbol{\vartheta}_{\mathcal M}=d_{\mathcal M}$), and the full parameter vector is
\begin{equation}
\boldsymbol{\theta}_{\mathcal M}
=
\left(
\boldsymbol{\eta},
\boldsymbol{\vartheta}_{\mathcal M}
\right),
\label{eq:full_parameter_vector}
\end{equation}
where the subscript $\mathcal M$ denotes the assumed SGWB source model. Joint Bayesian inference of $\boldsymbol{\theta}_{\mathcal M}$---via either Markov chain Monte Carlo (MCMC) or normalizing flows---constrains the SGWB spectral shape and amplitude to probe its physical origin.

By Bayes' theorem, the joint posterior density conditioned on the PTA data $D$ is
\begin{equation}
p(
\boldsymbol{\theta}_{\mathcal M}
\mid
D,\mathcal M)
=
\frac{
\mathcal L
(D\mid\boldsymbol{\theta}_{\mathcal M},\mathcal M)
\,
\pi(
\boldsymbol{\theta}_{\mathcal M}\mid\mathcal M)
}{
Z_{\mathcal M}
},
\label{eq:bayes}
\end{equation}
where $\mathcal L(D\mid\boldsymbol{\theta}_{\mathcal M},\mathcal M)$ is the
likelihood, $\pi(\boldsymbol{\theta}_{\mathcal M}\mid\mathcal M)$ is the prior,
and
\begin{equation}
Z_{\mathcal M}
=
\int
\mathcal L
(D\mid\boldsymbol{\theta}_{\mathcal M},\mathcal M)
\,
\pi(
\boldsymbol{\theta}_{\mathcal M}\mid\mathcal M)
\,
\dd\boldsymbol{\theta}_{\mathcal M}
\label{eq:evidence}
\end{equation}
is the Bayesian evidence (marginal likelihood). The Bayes factor comparing
models $\mathcal M_i$ and $\mathcal M_j$ is
\begin{equation}
B_{ij}
=
\frac{Z_{\mathcal M_i}}{Z_{\mathcal M_j}}.
\label{eq:bayes_factor}
\end{equation}

\subsection{Four inference paths}
\label{subsec:fourpaths}

\begin{figure*}[t]
\centering
\includegraphics[width=0.90\textwidth]{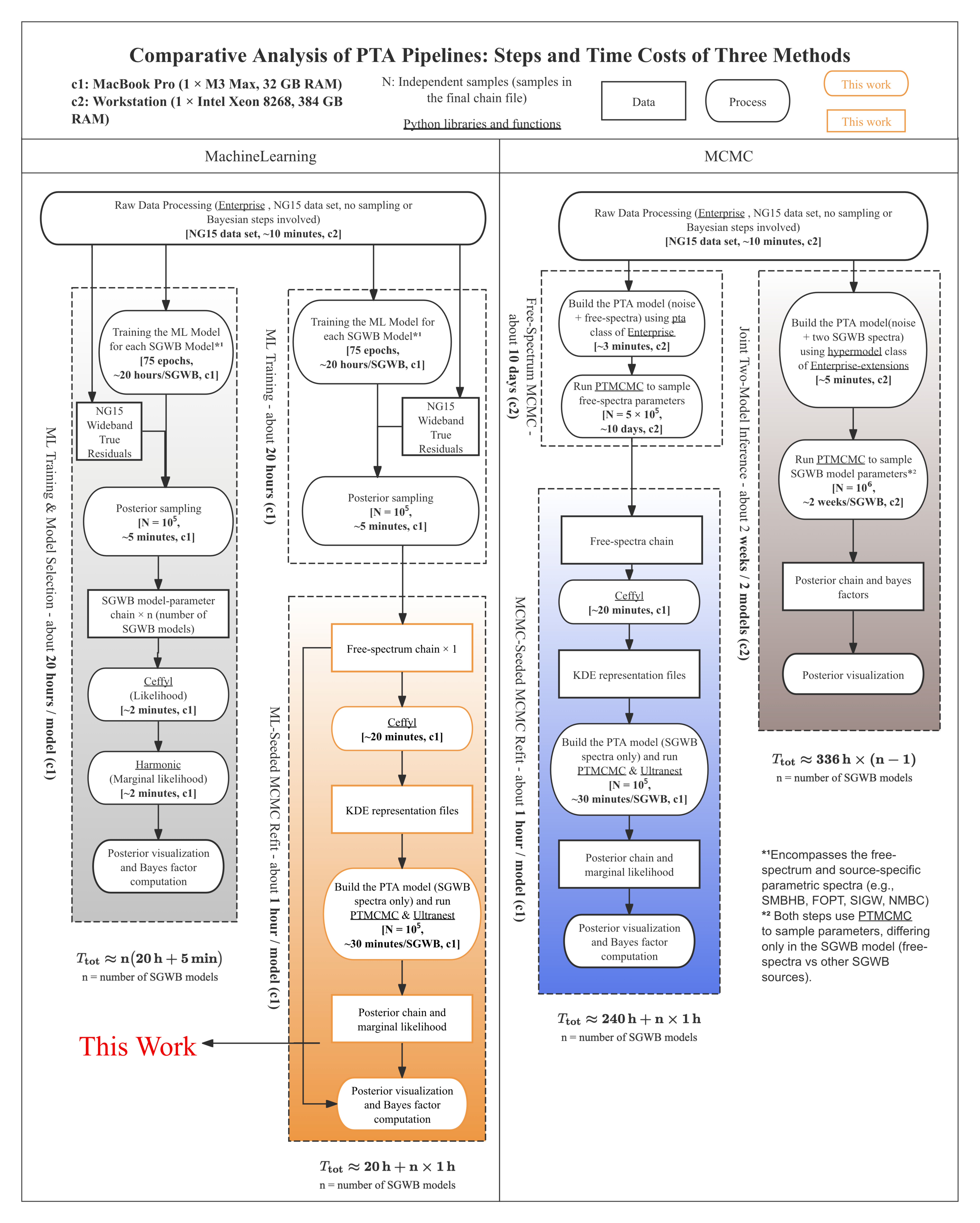}
\caption{
Comparative overview of four PTA inference and model-selection pipelines:
(left, Machine Learning) direct model-specific normalizing flows
(\texttt{ML-NF}, $\sim n(20~{\rm h}+5~{\rm min})$ on \texttt{c1}) and our
train-once free-spectrum normalizing-flow refit pipeline (\texttt{ML-NF-fs},
``This Work,'' $\sim 20~{\rm h}+n\times 1~{\rm h}$ on \texttt{c1});
(right, MCMC) MCMC-seeded free-spectrum refitting ($\sim 240~{\rm h}$ on
\texttt{c2} plus $n\times 1~{\rm h}$ on \texttt{c1}) and direct joint
two-model HyperModel MCMC inference ($\sim 336~{\rm h}\,(n-1)$ on \texttt{c2}).
}
\label{fig:pipeline_comparison}
\end{figure*}

Constraining the SGWB spectral shape and amplitude via joint Bayesian inference of the red-noise and SGWB parameters can be pursued within two computational frameworks: conventional Markov chain Monte Carlo (MCMC) sampling and normalizing-flow-based machine learning. Within each framework, multi-model inference can be organized in two distinct architectures---model-specific direct fitting or free-spectrum refitting---defining the four inference paths summarized in Table~\ref{tab:fourpaths} and illustrated in Fig.~\ref{fig:pipeline_comparison}. In the MCMC framework, one either samples each physical spectrum directly using \texttt{ENTERPRISE} and \texttt{PTMCMCSampler}~\cite{enterprise,justin_ellis_2017_1037579,NANOGrav:2023gor} or refits an MCMC free-spectrum posterior via \ceffyl~\cite{Lamb:2023jls,ceffyl} (see, e.g., Refs.~\cite{Li:2024oru,Lai:2025efh} for recent applications). Analogously, in the normalizing-flow framework, one either trains a separate model-specific flow for each physical spectrum (\texttt{ML-NF}~\cite{Shih:2023jme,Lai:2025xov}) or trains a single free-spectrum flow and refits multiple physical spectra (\texttt{ML-NF-fs}, this work).

\begin{table*}[t]
\caption{Classification of the four PTA inference paths by computational framework and spectral-fitting architecture.}
\label{tab:fourpaths}
\begin{ruledtabular}
\begin{tabular}{lcc}
Framework & Direct-fit architecture & Refit architecture \\
\hline
MCMC & Direct-fit MCMC~\cite{enterprise,justin_ellis_2017_1037579,NANOGrav:2023gor} & Refit MCMC~\cite{Lamb:2023jls,ceffyl,Li:2024oru,Lai:2025efh} \\
Normalizing flow & Direct-fit NF (\texttt{ML-NF})~\cite{Shih:2023jme,Lai:2025xov} & Refit NF (\texttt{ML-NF-fs}, this work) \\
\end{tabular}
\end{ruledtabular}
\end{table*}

\section{Train-once, refit-many normalizing-flow framework}
\label{sec:method}

To enable spectral refitting with a free-spectrum normalizing flow, we first generalize PTA normalizing-flow inference from the existing fixed two-parameter spectral interface~\cite{Shih:2023jme,Lai:2025xov} to dynamically configured multi-parameter spectral models.

\subsection{Extending PTA normalizing-flow inference to flexible spectral parameterizations}
\label{subsec:flexible_nf}

In previous PTA normalizing-flow analyses~\cite{Shih:2023jme,Lai:2025xov}, the number of SGWB source parameters was fixed to two,
\begin{equation}
    d_{\mathcal M}=2.
\end{equation}
To accommodate general physical spectra as well as free-spectrum refitting---where the SGWB is parameterized by a larger set of independent frequency-bin amplitudes ($d_{\mathcal M}=30$ in this work)---we replace the fixed two-parameter SGWB interface of Refs.~\cite{Shih:2023jme,Lai:2025xov} with a dynamically configured source block of arbitrary dimension $d_{\mathcal M}$. For $N_{\rm psr}=10$ pulsars (each characterized by an intrinsic red-noise amplitude and spectral index), the total target dimension is
\begin{equation}
D_{\mathcal M}=2N_{\rm psr}+d_{\mathcal M}=20+d_{\mathcal M}.
\label{eq:flexible_dimension_main}
\end{equation}
We apply this framework to four representative physical SGWB spectra: the canonical SMBHB spectrum fixing $\gamma=13/3$~\cite{Quinlan:1996vp,Phinney:2001di,Jaffe:2002rt,Wyithe:2002ep}, the general two-parameter power law~\cite{Hobbs:2009yn,Goncharov:2020krd}, the three-parameter SIGW box spectrum~\cite{Kohri:2018awv,Cai:2018dig,Adshead:2021hnm,Yuan:2020iwf,Ferrante:2022mui}, and the four-parameter sound-wave FOPT spectrum~\cite{Caprini:2015zlo,Hirose:2023bvl,Zhou:2020ojf,Bian:2023dnv}. As summarized in Table~\ref{tab:models_main}, combining these four physical models with the 30-parameter free-spectrum model spans source dimensions $d_{\mathcal M}=1,2,3,4,$ and $30$, corresponding to total target dimensions $D_{\mathcal M}=21, 22, 23, 24,$ and $50$. Complete spectral formulas and prior ranges are provided in Appendix~\ref{app:spectral_templates}.

\begin{table}[t]
\caption{SGWB spectral models, sampled source parameters, and target dimensions studied in this work.}
\label{tab:models_main}
\begin{ruledtabular}
\begin{tabular}{lccc}
Model & Sampled parameters & $d_{\mathcal M}$ & $D_{\mathcal M}$ \\
\hline
SMBHB & $\log_{10}A_{\rm SMBHB}$ & 1 & 21 \\
Power law & $\log_{10}A_{\rm PL},\gamma$ & 2 & 22 \\
SIGW box & $\log_{10}A_{\mathcal R},\log_{10}f_{\min},\log_{10}f_{\max}$ & 3 & 23 \\
FOPT & $\beta/H_*,T_*,\alpha_{\rm PT},v_b$ & 4 & 24 \\
Free spectrum & $\log_{10}\rho_1,\ldots,\log_{10}\rho_{30}$ & 30 & 50 \\
\end{tabular}
\end{ruledtabular}
\end{table}

\subsection{Normalizing-flow model construction, training, and posterior inference}
\label{subsec:nf}

Following our previous normalizing-flow framework~\cite{Lai:2025xov} (built upon \texttt{PTAflow}~\cite{Shih:2023jme,PTAflow}), training the conditional normalizing flow aims to optimize the parameterized conditional probability density $p_\phi(\widetilde{\boldsymbol{\theta}}_{\mathcal M,i} \mid \widetilde{\bm x}_i, \mathcal M)$ over simulated parameter vectors $\widetilde{\boldsymbol{\theta}}_{\mathcal M} = \{\widetilde{\boldsymbol{\theta}}_{\mathcal M,i}\}$ and simulated timing residuals $\widetilde{\bm x} = \{\widetilde{\bm x}_i\}$ under a given SGWB+noise model $\mathcal M$. Here, $i = 1, \dots, N_{\rm sim}$ indexes the simulated samples ($N_{\rm sim} = 2\times 10^5$, split $9{:}1$ into $N_{\rm train}=1.8\times 10^5$ training and $N_{\rm val}=2\times 10^4$ validation pairs), $D_{\mathcal M} = 20 + d_{\mathcal M}$ is the total dimensionality of the parameter vector $\boldsymbol{\theta}_{\mathcal M} = (\boldsymbol{\eta}, \boldsymbol{\vartheta}_{\mathcal M})$ ($D_{\mathcal M} = 21, 22, 23, 24,$ and $50$ for the five configurations in Table~\ref{tab:models_main}), and $\phi$ denotes the trainable weight parameters of the neural network, which are updated across training epochs until convergence, $\phi^{(n)} \to \phi_{\rm best}$. The end-to-end training and inference workflow is illustrated in Fig.~\ref{fig:app_nf_workflow} of Appendix~\ref{app:nf_training}.

In normalizing-flow-based inference, the conditional density $p_\phi(\widetilde{\boldsymbol{\theta}}_{\mathcal M,i} \mid \widetilde{\bm x}_i, \mathcal M)$ is mapped from a $D_{\mathcal M}$-dimensional uniform base distribution $p_{\rm base}(\widetilde{\bm z}_i) = \mathrm{Uniform}[-1,1]^{D_{\mathcal M}}$\footnote{Because we adopt uniform priors on all sampled red-noise and SGWB parameters (Table~\ref{tab:source_priors}), each bounded parameter $\theta$ is linearly rescaled from its prior range $[\theta_{\min}, \theta_{\max}]$ to $[-1,1]$ before entering $T_\phi$ via~\cite{PTAflow,Lai:2025xov}
\begin{equation}
\widetilde{\theta} = 2\,\frac{\theta - \theta_{\min}}{\theta_{\max} - \theta_{\min}} - 1,
\label{eq:parameter_rescaling}
\end{equation}
so that a uniform prior maps directly to a uniform base distribution on $[-1,1]^{D_{\mathcal M}}$.} via the Jacobian determinant $|\det(\partial\widetilde{\bm z}_i / \partial\widetilde{\boldsymbol{\theta}}_{\mathcal M,i})|$,
\begin{equation}
\label{eq:flow_prob_simu}
p_\phi(\widetilde{\boldsymbol{\theta}}_{\mathcal M,i} \mid \widetilde{\bm x}_i, \mathcal M)
=
p_{\rm base}(\widetilde{\bm z}_i)
\cdot
\left|
\det\left(
\frac{\partial\widetilde{\bm z}_i}{\partial\widetilde{\boldsymbol{\theta}}_{\mathcal M,i}}
\right)
\right|,
\end{equation}
where $\widetilde{\bm z}_i \equiv T_\phi(\widetilde{\boldsymbol{\theta}}_{\mathcal M,i}; \widetilde{\bm x}_i, \mathcal M)$, with $T_\phi: \widetilde{\boldsymbol{\theta}}_{\mathcal M} \mapsto \widetilde{\bm z}$ denoting an invertible transformation constructed from masked piecewise rational-quadratic autoregressive spline flows interleaved with permutation layers~\cite{nflows,durkan2019neural,papamakarios2017masked,papamakarios2021normalizing}. At each training iteration, the Jacobian determinant tracks the change in probability density under $T_\phi$ conditioned on the simulated residual vector $\widetilde{\bm x}_i$ (see Appendix~\ref{app:nf_training} and Table~\ref{tab:app_training} for architecture and data-generation details).

During training, the network loads pairs of simulated parameters and residuals $(\{\widetilde{\boldsymbol{\theta}}_{\mathcal M,i}\}, \{\widetilde{\bm x}_i\})$ and updates the weights $\phi$ to minimize the negative log-likelihood loss function. Following Ref.~\cite{papamakarios2021normalizing}, the loss function is defined via Eq.~\eqref{eq:flow_prob_simu} as
\begin{align}\label{eq:loss}
\nonumber
\mathrm{Loss}(\phi)
&\equiv
-\frac{1}{N_{\rm train}}
\sum_{i=1}^{N_{\rm train}}
\ln p_\phi(\widetilde{\boldsymbol{\theta}}_{\mathcal M,i} \mid \widetilde{\bm x}_i, \mathcal M) \\
\nonumber &=
-\frac{1}{N_{\rm train}}
\sum_{i=1}^{N_{\rm train}}
\Bigg[
\ln p_{\rm base}(\widetilde{\bm z}_i) \Bigg.\\
&\Bigg.+
\ln\left|
\det\!\left(
\frac{\partial T_\phi(\widetilde{\boldsymbol{\theta}}_{\mathcal M,i}; \widetilde{\bm x}_i, \mathcal M)}{\partial\widetilde{\boldsymbol{\theta}}_{\mathcal M,i}}
\right)
\right|
\Bigg].
\end{align}
In each training iteration, for the uniform base distribution $p_{\rm base}(\widetilde{\bm z}_i) = 2^{-D_{\mathcal M}}$ on $[-1,1]^{D_{\mathcal M}}$, $\ln p_{\rm base}(\widetilde{\bm z}_i) = -D_{\mathcal M}\ln 2$ is a constant term, whereas the log-Jacobian term $\ln|\det(\partial T_\phi / \partial\widetilde{\boldsymbol{\theta}}_{\mathcal M,i})|$ is the trainable term. Consequently, the weights $\phi$ are updated within the training loop according to
\begin{align}\label{eq:loop}
\nonumber
\phi^{(0)} &= \phi_{\rm init}, \\
\nonumber
\phi^{(n+1)} &= \phi^{(n)} - \alpha_t\,\nabla_\phi\,\mathrm{Loss}(\phi), \\
\nabla_\phi\,\mathrm{Loss}(\phi)
&=
-\frac{1}{N_{\rm train}}
\sum_{i=1}^{N_{\rm train}}
\nabla_\phi
\ln\left|
\det\!\left(
\frac{\partial T_\phi(\widetilde{\boldsymbol{\theta}}_{\mathcal M,i}; \widetilde{\bm x}_i, \mathcal M)}{\partial\widetilde{\boldsymbol{\theta}}_{\mathcal M,i}}
\right)
\right|,
\end{align}
where $\alpha_t$ is the learning rate (initialized at $\alpha_0 = 10^{-3}$ and multiplied by $0.75$ whenever the validation loss fails to improve for two consecutive epochs). Through successive training epochs ($75$ epochs for the four physical models with $D_{\mathcal M}=21$--$24$, and $100$ epochs for the free-spectrum model with $D_{\rm FS}=50$), the weights converge to the optimal checkpoint yielding the minimum validation loss, $\phi^{(n)} \to \phi_{\rm best}$.

Once the optimal weights $\phi_{\rm best}$ are obtained, posterior parameter inference on the real observational NG15 timing residuals $\bm x_{\rm obs}$ proceeds rapidly ($\lesssim 5~{\rm min}$) by drawing $N_{\rm post} = 10^5$ independent samples $\{\bm z_\ell\}$ from the base distribution $p_{\rm base}(\bm z)$ and applying the trained inverse mapping $T_{\phi_{\rm best}}^{-1}$:
\begin{equation}\label{eq:sample_generation}
\boldsymbol{\theta}_{\mathcal M,\ell}
=
T_{\phi_{\rm best}}^{-1}(\bm z_\ell; \bm x_{\rm obs}, \mathcal M),
\qquad
\ell = 1, \dots, N_{\rm post},
\end{equation}
followed by the inverse linear rescaling of Eq.~\eqref{eq:parameter_rescaling}. Correspondingly, the learned posterior distribution conditioned on the observational data $\bm x_{\rm obs}$ is given by
\begin{equation}\label{eq:true_prob}
\begin{aligned}
p_{\phi_{\rm best}}(\boldsymbol{\theta}_{\mathcal M} \mid \bm x_{\rm obs}, \mathcal M)
&=
p_{\rm base}\!\left(T_{\phi_{\rm best}}(\boldsymbol{\theta}_{\mathcal M}; \bm x_{\rm obs}, \mathcal M)\right)
\\
&\quad\times
\left|
\det\left(
\frac{\partial T_{\phi_{\rm best}}(\boldsymbol{\theta}_{\mathcal M}; \bm x_{\rm obs}, \mathcal M)}{\partial\boldsymbol{\theta}_{\mathcal M}}
\right)
\right|
\\
&\simeq
p(\boldsymbol{\theta}_{\mathcal M} \mid D, \mathcal M).
\end{aligned}
\end{equation}

\subsection{Train once: the 30-parameter free-spectrum model}
\label{subsec:train_once}

In the free-spectrum model ($\mathcal M_{\rm FS}$), rather than imposing a prescribed functional form on the SGWB, the stochastic power is parameterized by $N_f = 30$ independent residual amplitudes $\boldsymbol{\rho} = (\rho_1,\ldots,\rho_{30})$ at the Fourier frequencies $f_k = k/T_{\rm obs}$ ($k=1,\ldots,30$). Combining these 30 SGWB amplitudes with the 20 intrinsic pulsar red-noise parameters $\boldsymbol{\eta}$ yields the 50-dimensional target parameter vector
\begin{equation}
\boldsymbol{\theta}_{\rm FS}
=
\left(
\boldsymbol{\eta},
\log_{10}\rho_1,\ldots,\log_{10}\rho_{30}
\right),
\qquad
D_{\rm FS}=20+30=50.
\label{eq:theta_fs_main}
\end{equation}
Consistent with the NANOGrav and \ceffyl\ convention~\cite{Lamb:2023jls,ceffyl,NANOGrav:2023gor}, the one-sided timing-residual PSD in frequency bin $k$ is $S(f_k)=\rho_k^2 T_{\rm obs}$, so that a physical characteristic-strain spectrum $h_c(f_k;\boldsymbol{\vartheta}_{\mathcal M},\mathcal M)$ and the corresponding dimensionless gravitational-wave energy density $\Omega_{\rm GW}(f_k)h^2$ map to $\rho_k$ via
\begin{align}
\nonumber\rho_k^2(\boldsymbol{\vartheta}_{\mathcal M},\mathcal M)
&=
\frac{h_c^2(f_k;\boldsymbol{\vartheta}_{\mathcal M},\mathcal M)}{12\pi^2 f_k^3T_{\rm obs}},
\\
\Omega_{\rm GW}(f_k)h^2
&=
\frac{8\pi^4}{H_{100}^2}f_k^5 T_{\rm obs}\rho_k^2.
\label{eq:rho_main}
\end{align}

Following the training and inference procedure of Sec.~\ref{subsec:nf}, we train a single 50-dimensional conditional normalizing flow for $\mathcal M_{\rm FS}$ ($100$ epochs, $\simeq 24.5~{\rm h}$). Conditioned on the observed NG15 residual vector $\bm x_{\rm obs}$ via Eqs.~\eqref{eq:sample_generation} and \eqref{eq:true_prob}, the trained flow $p_{\phi_{\rm best}}(\boldsymbol{\theta}_{\rm FS}\mid\bm x_{\rm obs},\mathcal M_{\rm FS})$ generates $N_{\rm post}=10^5$ posterior samples across all 30 frequency bins in $\sim 5~{\rm min}$ without committing to any specific physical source spectrum. Marginalizing over the 20 pulsar red-noise parameters $\boldsymbol{\eta}$ and the remaining $29$ frequency bins produces a set of 30 one-dimensional marginal posteriors,
\begin{equation}
p_k(\rho_k\mid D)
\equiv
p_{\phi_{\rm best}}(\rho_k\mid\bm x_{\rm obs},\mathcal M_{\rm FS}),
\qquad
k = 1,\ldots,30,
\label{eq:rho_marginal}
\end{equation}
which compresses the 50-dimensional joint posterior into a reusable intermediate spectral representation:
\begin{equation}
\mathcal S_{\rm FS}(D)
=
\left\{
p_k(\rho_k\mid D)
\right\}_{k=1}^{30}.
\label{eq:spectral_representation}
\end{equation}

\subsection{Refit many: physical-spectrum inference}
\label{subsec:refit_main}

Following Ref.~\cite{Lamb:2023jls} and its implementation in \ceffyl~\cite{ceffyl,the_nanograv_collaboration_2023_10344086}, each one-dimensional marginal posterior $p_k(\rho_k\mid D)$ in Eq.~\eqref{eq:spectral_representation} is reconstructed from the $k$th frequency-bin values $\{\rho_k^{(\ell)}\}_{\ell=1}^{N_{\rm post}}$ of the normalizing-flow posterior samples generated via Eq.~\eqref{eq:sample_generation} using one-dimensional kernel density estimation (KDE),
\begin{equation}
\widehat{p}_k(\rho_k)
=
\frac{1}{N_{\rm post} h_k}
\sum_{\ell=1}^{N_{\rm post}}
K\!\left(
\frac{\rho_k - \rho_k^{(\ell)}}{h_k}
\right),
\label{eq:kde_main}
\end{equation}
where $K$ is the smoothing kernel function and $h_k$ is the bandwidth. Because $p_k(\rho_k\mid D) \propto \mathcal L_k(D\mid\rho_k)\pi_k(\rho_k)$, dividing out the uniform free-spectrum prior $\pi_k(\rho_k)$ reconstructs an effective single-bin likelihood factor $\widetilde{\mathcal L}_k(D\mid\rho_k) \propto p_k(\rho_k\mid D)/\pi_k(\rho_k)$.

Under the frequency-factorization approximation across all $30$ retained frequency bins  ($k=1,\ldots,30$), a candidate physical model $\mathcal M$ with low-dimensional source parameter vector $\boldsymbol{\vartheta}_{\mathcal M}$ predicts amplitudes $\rho_k(\boldsymbol{\vartheta}_{\mathcal M},\mathcal M)$ via Eq.~\eqref{eq:rho_main}, yielding the factorized physical-model refit likelihood
\begin{equation}
\widetilde{\mathcal L}_{\mathcal M}
(D\mid\boldsymbol{\vartheta}_{\mathcal M})
\propto
\prod_{k=1}^{30}
\frac{
p_k\!\left[\rho_k(\boldsymbol{\vartheta}_{\mathcal M},\mathcal M)\mid D\right]
}{
\pi_k\!\left[\rho_k(\boldsymbol{\vartheta}_{\mathcal M},\mathcal M)\right]
}.
\label{eq:refit_main}
\end{equation}
Multiplying Eq.~\eqref{eq:refit_main} by the physical prior $\pi_{\mathcal M}(\boldsymbol{\vartheta}_{\mathcal M})$ and sampling the resulting low-dimensional parameter space ($d_{\mathcal M}=1$--$4$) with \texttt{PTMCMCSampler}~\cite{justin_ellis_2017_1037579} or nested sampling yields the refit posterior
\begin{equation}
\widetilde p
(
\boldsymbol{\vartheta}_{\mathcal M}
\mid D,\mathcal M)
=
\frac{
\widetilde{\mathcal L}_{\mathcal M}
(D\mid\boldsymbol{\vartheta}_{\mathcal M})
\,
\pi_{\mathcal M}
(
\boldsymbol{\vartheta}_{\mathcal M})
}{
\widetilde Z_{\mathcal M}
},
\label{eq:refit_posterior}
\end{equation}
the approximate model evidence
\begin{equation}
\widetilde Z_{\mathcal M}
=
\int
\widetilde{\mathcal L}_{\mathcal M}
(
D\mid\boldsymbol{\vartheta}_{\mathcal M})
\,
\pi_{\mathcal M}
(
\boldsymbol{\vartheta}_{\mathcal M})
\,
\dd\boldsymbol{\vartheta}_{\mathcal M},
\label{eq:refit_evidence}
\end{equation}
and the pairwise approximate Bayes factors
\begin{equation}
\widetilde B_{ij}
=
\frac{\widetilde Z_{\mathcal M_i}}{\widetilde Z_{\mathcal M_j}}.
\label{eq:refit_bf}
\end{equation}
We use tildes in Eqs.~\eqref{eq:refit_main}--\eqref{eq:refit_bf} to distinguish quantities derived under the factorized free-spectrum approximation from those of the unfactorized joint PTA likelihood in Eqs.~\eqref{eq:bayes}--\eqref{eq:bayes_factor}.

In summary, the two-stage train-once, refit-many pipeline (\texttt{ML-NF-fs}) proceeds through the hierarchy of approximations
\begin{equation}
\boxed{
\begin{aligned}
D
&\xrightarrow{\text{train once (NF)}}
p_{\phi_{\rm best}}
(
\boldsymbol{\theta}_{\rm FS}
\mid \bm x_{\rm obs},\mathcal M_{\rm FS})
\\
&\xrightarrow{\text{marginalize }\boldsymbol{\eta}}
\mathcal S_{\rm FS}(D)=\left\{
p_k(\rho_k\mid D)
\right\}_{k=1}^{30}
\\
&\xrightarrow{\text{\ceffyl\ KDE}}
\widetilde{\mathcal L}_{\mathcal M}
(
D\mid\boldsymbol{\vartheta}_{\mathcal M})
\\
&\xrightarrow{\text{refit many}}
\widetilde p
(
\boldsymbol{\vartheta}_{\mathcal M}
\mid D,\mathcal M),
\quad
\widetilde Z_{\mathcal M},
\quad
\widetilde B_{ij}.
\end{aligned}
}
\label{eq:inference_hierarchy}
\end{equation}

\section{Free-spectrum validation}
\label{sec:fs_validation}

\begin{figure*}[t]
    \centering
    \includegraphics[width=0.96\textwidth]{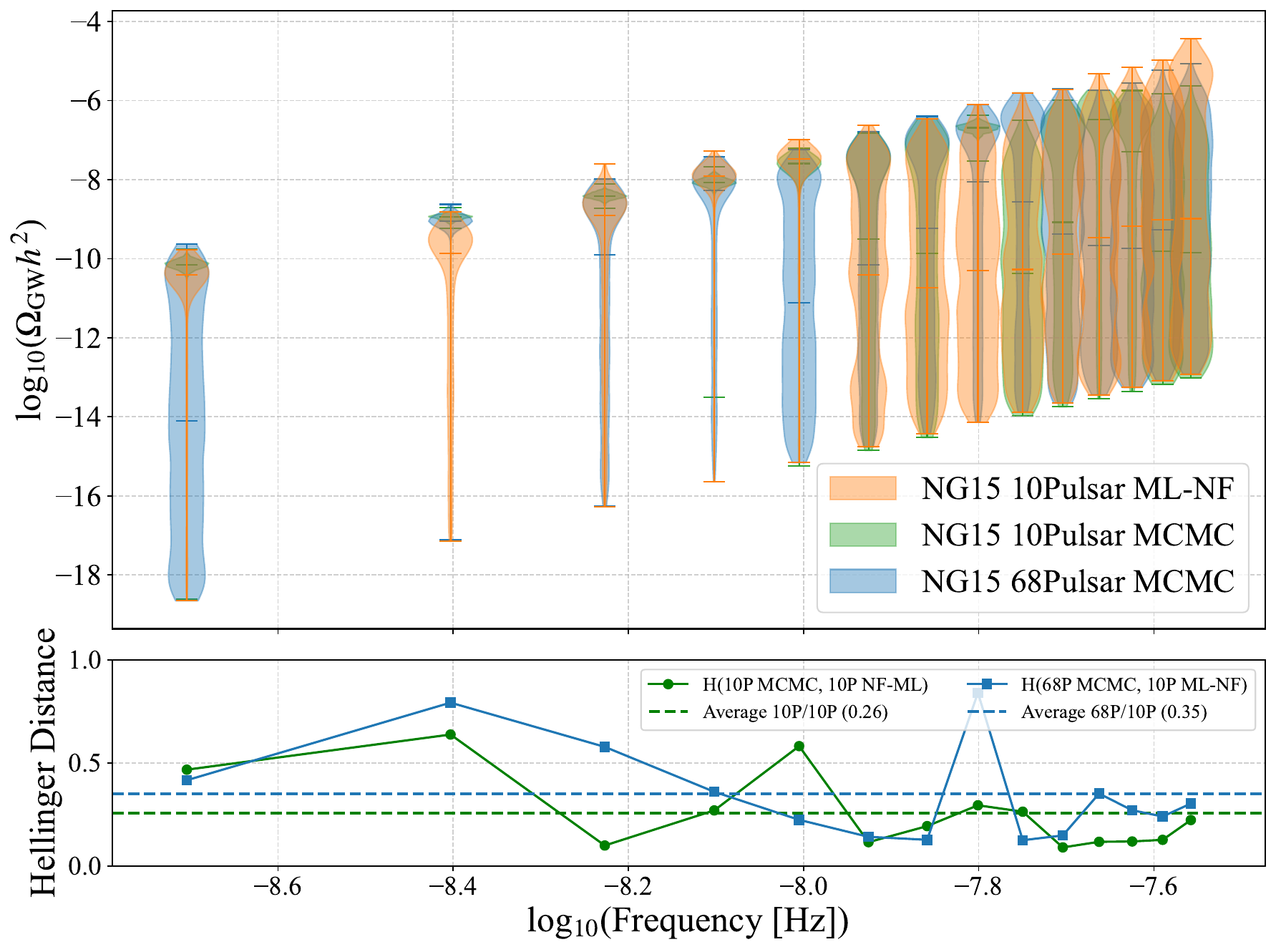}
    \caption{
    Free-spectrum validation across the lowest 14 Fourier frequency bins
    (out of the 30 bins jointly inferred by the flow and used in the
    downstream \ceffyl\ refits).
    Top: marginalized frequency-bin posteriors for the ten-pulsar
    normalizing-flow analysis (orange), the corresponding ten-pulsar
    MCMC analysis (green), and the published 68-pulsar NANOGrav MCMC
    reference (blue), converted to $\Omega_{\rm GW}(f)h^2$ via
    Eq.~\eqref{eq:rho_main}.
    Bottom: binwise Hellinger distances between the ten-pulsar NF and
    ten-pulsar MCMC marginals (green circles, mean $\overline H_{\rm 10P} = 0.2569$)
    and between the ten-pulsar NF and 68-pulsar MCMC marginals (blue squares,
    mean $\overline H_{\rm 68P/10P} = 0.3511$).
    }
    \label{fig:freespectrum}
\end{figure*}

Before reusing the learned free-spectrum representation $\mathcal S_{\rm FS}(D)$ for downstream physical-model refits, we first validate it at the frequency-resolved level against conventional MCMC sampling. Figure~\ref{fig:freespectrum} compares the marginalized free-spectrum posteriors---converted from $\rho_k$ to $\Omega_{\rm GW}(f_k)h^2$ via Eq.~\eqref{eq:rho_main}---across three analyses: (i) our ten-pulsar conditional normalizing flow trained on all 30 frequency bins (\texttt{NG15 10Pulsar ML-NF}, orange). The result obtained following the method described in Sec.~\ref{subsec:nf}, (ii) the corresponding ten-pulsar MCMC free-spectrum analysis using identical priors and noise assumptions (\texttt{NG15 10Pulsar MCMC}, green), and (iii) the published 68-pulsar NANOGrav MCMC free-spectrum posterior (\texttt{NG15 68Pulsar MCMC}, blue)~\cite{NANOGrav:2023gor}, included for external physical context. Although the normalizing flow jointly infers all $30$ frequency bins (and all $30$ bins are passed to \ceffyl\ in Eq.~\eqref{eq:refit_main}), Fig.~\ref{fig:freespectrum} displays the lowest $14$ Fourier frequency bins ($f_1,\ldots,f_{14}$) where the SGWB signal constraint is concentrated, matching the 14-frequency range used in our parametric SGWB simulations.

To quantify the discrepancy between any two normalized one-dimensional marginal posteriors $p(\theta)$ and $q(\theta)$, we evaluate the Hellinger distance~\cite{Hellinger+1909+210+271,Lamb:2023jls,Lai:2025xov},
\begin{align}
\nonumber H(p,q)
&=
\left[
\frac{1}{2}\int\left(\sqrt{p(\theta)}-\sqrt{q(\theta)}\right)^2\dd\theta
\right]^{1/2}\\
&=
\left[
1-\int\sqrt{p(\theta)q(\theta)}\,\dd\theta
\right]^{1/2},
\label{eq:hellinger_def}
\end{align}
which satisfies $0 \le H(p,q) \le 1$ ($H=0$ for identical distributions and $H=1$ for disjoint supports). In the bottom panel of Fig.~\ref{fig:freespectrum}, a separate $H_k$ is evaluated in each displayed frequency bin and summarized by the arithmetic mean $\overline H$.

For the controlled ten-pulsar comparison (\texttt{10P ML-NF} vs.\ \texttt{10P MCMC}), the mean binwise Hellinger distance across the displayed bins is
\begin{equation}
\overline H_{\rm 10P}
=
 0.2569,
\label{eq:H_10p_result}
\end{equation}
whereas the cross-array comparison against the 68-pulsar NANOGrav posterior (\texttt{10P ML-NF} vs.\ \texttt{68P MCMC}) yields
\begin{equation}
\overline H_{\rm 68P/10P}
=
0.3511.
\label{eq:H_68p_result}
\end{equation}
We emphasize that only Eq.~\eqref{eq:H_10p_result} measures the approximation accuracy of the normalizing flow relative to MCMC on the same inference problem; the larger value in Eq.~\eqref{eq:H_68p_result} reflects the difference in information content and noise modeling between the 10-pulsar benchmark and the full 68-pulsar array. Across individual frequency bins, only a few low-frequency bins exhibit noticeable discrepancies, whereas the remaining bins---especially at higher frequencies---show closely matched posteriors with small Hellinger distances ($H_k \lesssim 0.2$). This agreement confirms that the trained free-spectrum normalizing flow provides a reliable intermediate spectral representation for the downstream physical-model refits presented in Sec.~\ref{sec:multimodel}.

\section{Multi-model posterior inference and Bayesian model comparison}
\label{sec:multimodel}

\subsection{Posterior distributions of physical SGWB models}
\label{subsec:parameter_inference}

\begin{figure*}[t]
\centering
\includegraphics[width=0.39\textwidth]{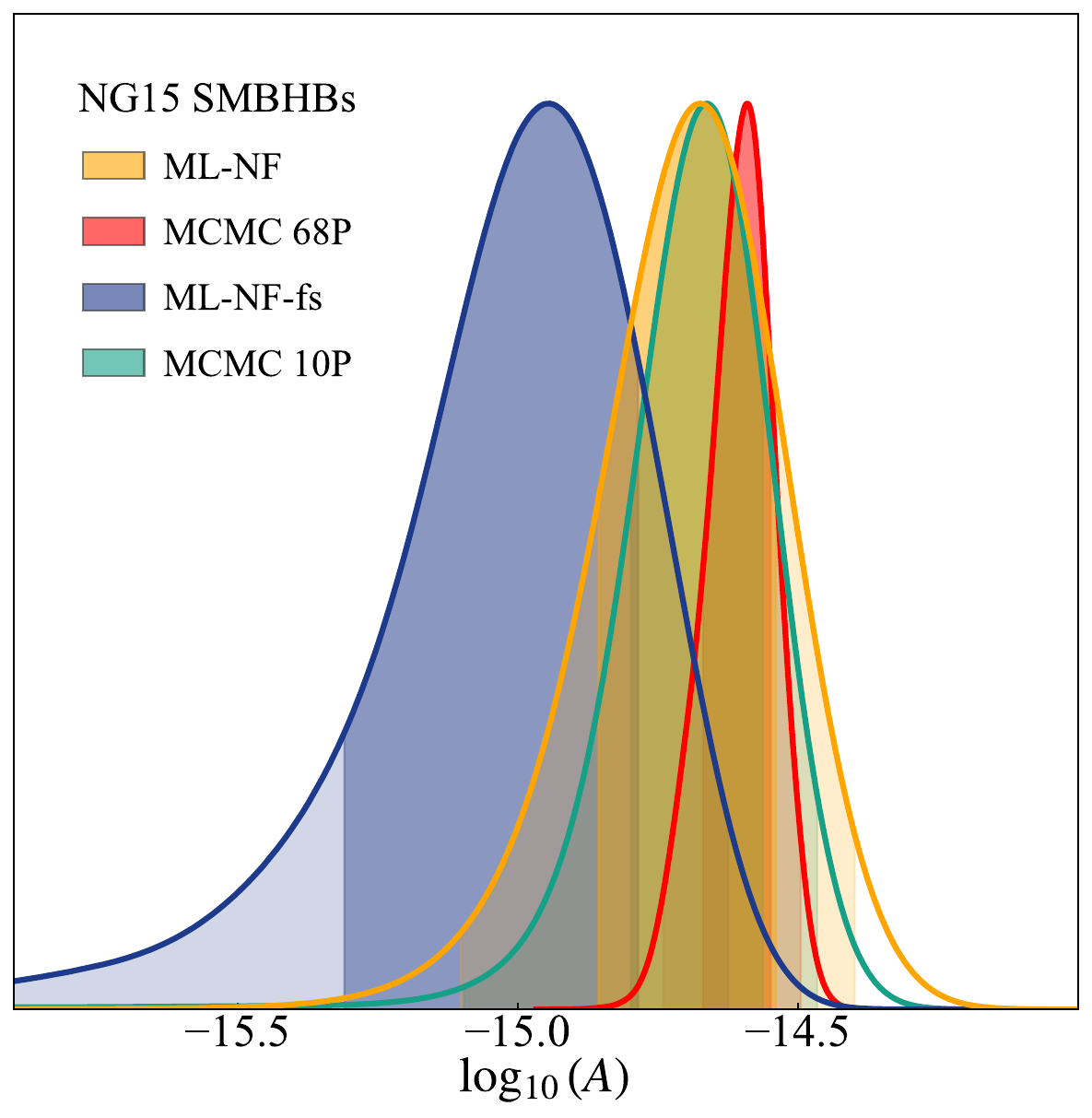}
\hfill
\includegraphics[width=0.48\textwidth]{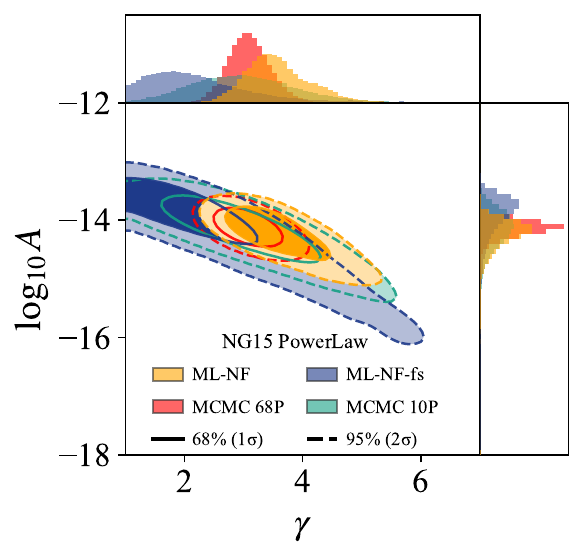}
\caption{
Posterior distributions for the one-parameter canonical SMBHB model in $\log_{10}A_{\rm SMBHB}$ (left) and the two-parameter power-law model in the $(\gamma,\log_{10}A_{\rm PL})$ plane (right). In each panel, we compare the direct-fit 10-pulsar normalizing flow (\texttt{ML-NF}, orange), the train-once NF-seeded free-spectrum refit (\texttt{ML-NF-fs}, blue), the 10-pulsar MCMC-seeded free-spectrum refit (\texttt{MCMC 10P}, green), and the 68-pulsar NANOGrav MCMC reference (\texttt{MCMC 68P}, red), with $68\%$ ($1\sigma$) and $95\%$ ($2\sigma$) credible regions indicated.
}
\label{fig:posterior_simple}
\end{figure*}

\begin{figure*}[t]
\centering
\includegraphics[width=0.46\textwidth]{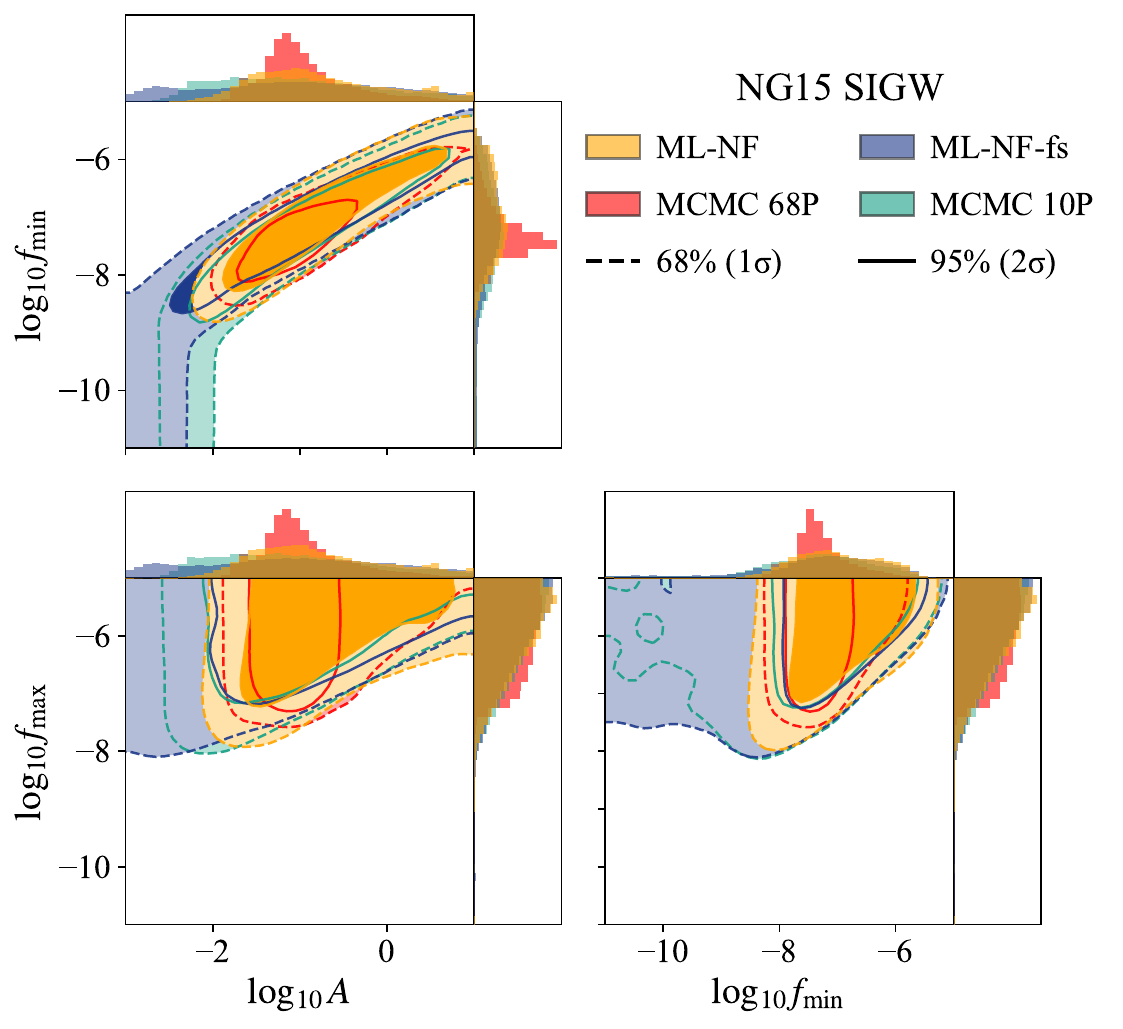}
\hfill
\includegraphics[width=0.49\textwidth]{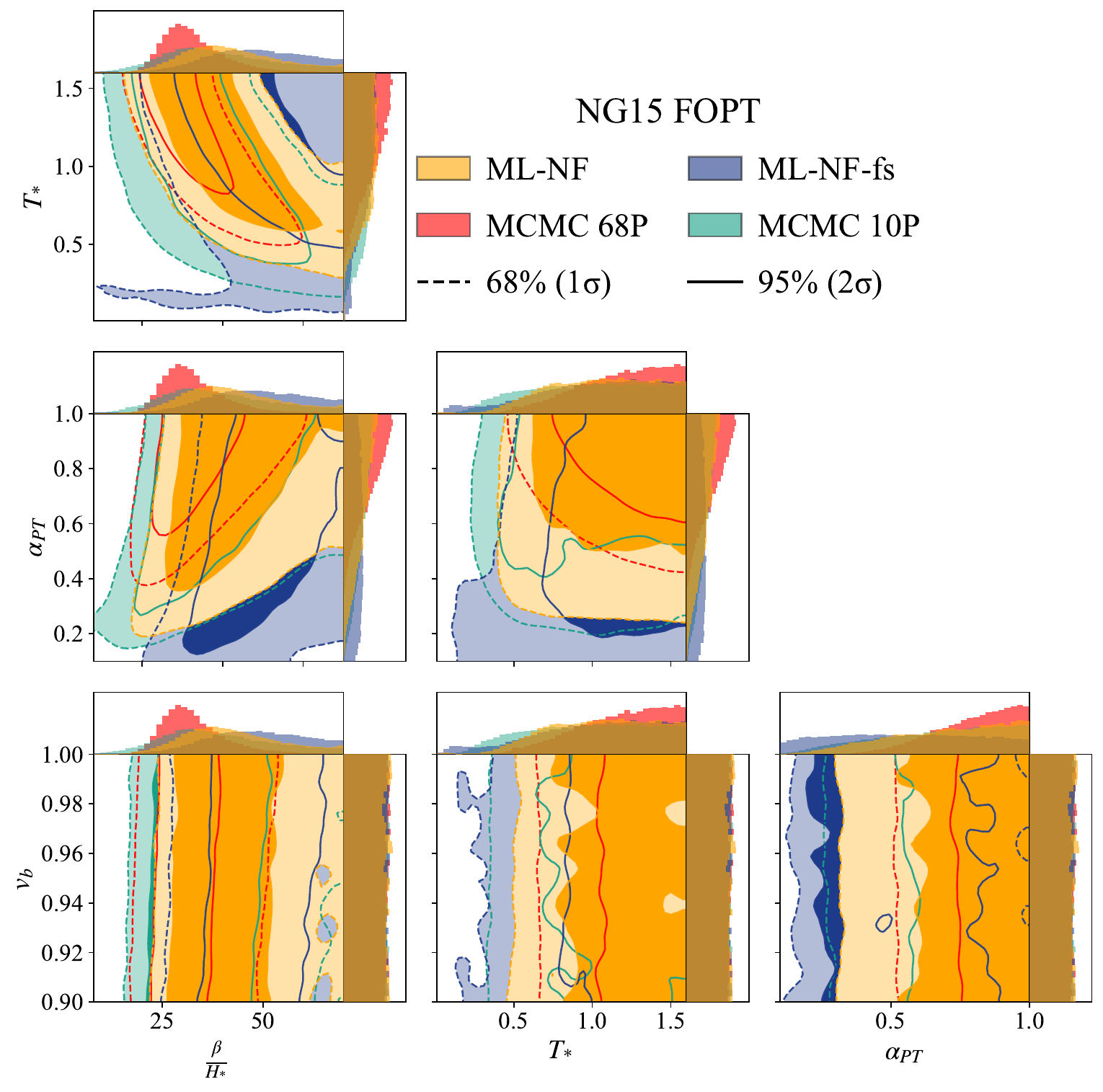}
\caption{
Posterior distributions for the three-parameter SIGW-box model in $(\log_{10}A_{\mathcal R},\log_{10}f_{\min},\log_{10}f_{\max})$ (left) and the four-parameter FOPT model in $(\beta/H_*,T_*,\alpha_{\rm PT},v_b)$ (right). Color conventions and credible contours ($68\%$ and $95\%$) are identical to Fig.~\ref{fig:posterior_simple}.
}
\label{fig:posterior_complex}
\end{figure*}

Using the trained normalizing flows and the \ceffyl\ refitting procedure described in Sec.~\ref{sec:method}, we infer the posterior distributions for the four representative SGWB source models listed in Table~\ref{tab:models_main}: SMBHB ($d_{\mathcal M}=1$), power law ($d_{\mathcal M}=2$), SIGW box ($d_{\mathcal M}=3$), and FOPT ($d_{\mathcal M}=4$). Figures~\ref{fig:posterior_simple} and \ref{fig:posterior_complex} display the resulting posterior distributions across the four inference paths defined in Table~\ref{tab:fourpaths}:
(i) direct-fit ten-pulsar normalizing flow (\texttt{ML-NF}, orange),
(ii) train-once ten-pulsar free-spectrum normalizing flow refitted via \ceffyl\ (\texttt{ML-NF-fs}, blue, this work),
(iii) ten-pulsar MCMC free-spectrum refitted via \ceffyl\ (\texttt{MCMC 10P}, green), and
(iv) the published 68-pulsar NANOGrav MCMC reference (\texttt{MCMC 68P}, red)~\cite{NANOGrav:2023gor,NANOGrav:2023hvm}.

As shown in Figs.~\ref{fig:posterior_simple} and \ref{fig:posterior_complex}, the posterior distributions obtained from both the ten-pulsar direct-fit flow (\texttt{ML-NF}) and the ten-pulsar train-once free-spectrum refit (\texttt{ML-NF-fs}) are consistent with the MCMC benchmarks (\texttt{MCMC 10P} and \texttt{MCMC 68P}), localizing the physical parameters to similar regions across the broad prior parameter space and capturing the primary degeneracy directions across all four SGWB models:
\begin{enumerate}
\item For the one-parameter SMBHB model (Fig.~\ref{fig:posterior_simple}, left), across the six-order-of-magnitude prior range $\log_{10}A_{\rm SMBHB}\in[-18,-12]$, \texttt{ML-NF} and \texttt{MCMC 10P} peak near $\log_{10}A_{\rm SMBHB}\simeq -14.8$, while \texttt{ML-NF-fs} peaks near $-14.9$ with a slightly broader distribution whose $1\sigma$ and $2\sigma$ intervals overlap substantially with both the \texttt{MCMC 10P} and \texttt{MCMC 68P} references.
\item For the two-parameter power-law model (Fig.~\ref{fig:posterior_simple}, right), all four methods recover the characteristic $(\log_{10}A_{\rm PL},\gamma)$ degeneracy, with the ten-pulsar train-once refit (\texttt{ML-NF-fs}) closely tracking the $1\sigma$ and $2\sigma$ contours of its matched ten-pulsar MCMC counterpart (\texttt{MCMC 10P}).
\item For the three-parameter SIGW-box model (Fig.~\ref{fig:posterior_complex}, left) and the four-parameter FOPT model (Fig.~\ref{fig:posterior_complex}, right), both ten-pulsar flows (\texttt{ML-NF} and \texttt{ML-NF-fs}) reproduce the dominant correlation structures among $(\log_{10}A_{\mathcal R},\log_{10}f_{\min},\log_{10}f_{\max})$ and $(\beta/H_*,T_*,\alpha_{\rm PT},v_b)$ seen in the MCMC analyses.
\end{enumerate}
The differences in contour widths---namely that \texttt{ML-NF-fs} adopts a broader, more conservative coverage in the tails whereas the direct-fit \texttt{ML-NF} contours are more concentrated near the high-density core---reflect the finite number of training epochs ($75$ epochs for \texttt{ML-NF} versus $100$ epochs for \texttt{ML-NF-fs}), the reduced pulsar subset ($N_{\rm psr}=10$ versus $68$), and the relative parameter dimensionality between the SGWB block ($d_{\mathcal M}=1$--$4$ in \texttt{ML-NF} versus $30$ in \texttt{ML-NF-fs}) and the 20-dimensional red-noise block. Nevertheless, the central credible regions across all four methods overlap consistently, demonstrating that the train-once free-spectrum refit achieves parameter constraints comparable to traditional MCMC sampling. 

Following our previous analysis~\cite{Lai:2025xov}, Table~\ref{tab:hellinger_summary} summarizes the Hellinger distances $H$ defined in Eq.~\eqref{eq:hellinger_def} across all studied SGWB models. Bounded between $0$ and $1$, smaller values of $H$ indicate closer agreement between distributions~\cite{Devroye1996APT,NANOGrav:2023tcn,Lai:2025xov}. Along with the free-spectrum validation results ($\overline H_{\rm 10P}=0.2569$ and $\overline H_{\rm 68P/10P}=0.3511$ from Fig.~\ref{fig:freespectrum}), the physical-model Hellinger distances confirm that both the multi-parameter direct flows and the reusable free-spectrum flow achieve posterior accuracy comparable to standard MCMC sampling.

\begin{table}[t]
\caption{Summary of Hellinger distances $H$ for the SGWB models studied in this work. The first four rows report the marginal Hellinger distances for the physical SGWB models ($d_{\mathcal M}=1$--$4$), while the final two rows report the mean binwise free-spectrum Hellinger distances ($d_{\rm FS}=30$) from Fig.~\ref{fig:freespectrum}.}
\label{tab:hellinger_summary}
\begin{ruledtabular}
\begin{tabular}{llc}
SGWB model & Comparison & $H$ \\
\hline
SMBHB ($d_{\mathcal M}=1$) & 10P ML--NF vs.\ 68P MCMC & $0.2193$ \\
Power law ($d_{\mathcal M}=2$) & 10P ML--NF vs.\ 68P MCMC & $0.4071$ \\
SIGW box ($d_{\mathcal M}=3$) & 10P ML--NF vs.\ 68P MCMC & $0.2874$ \\
FOPT ($d_{\mathcal M}=4$) & 10P ML--NF vs.\ 68P MCMC & $0.5196$ \\
\hline
Free spectrum ($d_{\rm FS}=30$) & 10P ML--NF vs.\ 68P MCMC & $0.3511$ \\
Free spectrum ($d_{\rm FS}=30$) & 10P ML--NF vs.\ 10P MCMC & $0.2569$ \\
\end{tabular}
\end{ruledtabular}
\end{table}

\subsection{Bayes factors and SGWB model comparison}
\label{sec:model_comparison}

Quantitative model comparison across competing SGWB candidates is essential for investigating the physical origin of the nanohertz signal. In the train-once, refit-many pipeline (\texttt{ML-NF-fs}), we evaluate the marginal likelihood $\widetilde Z_{\mathcal M}$ for each physical model by applying nested sampling to the 30-bin \ceffyl\ refit likelihood in Eq.~\eqref{eq:refit_main}, and compute the pairwise Bayes factors $\widetilde B_{ij} = \widetilde Z_{\mathcal M_i}/\widetilde Z_{\mathcal M_j}$ via Eq.~\eqref{eq:refit_bf}. To directly test the accuracy of replacing the upstream MCMC free-spectrum chain with our normalizing flow, Table~\ref{tab:bf_refit} compares the complete $4\times 4$ matrix of Bayes factors obtained from the ten-pulsar MCMC-seeded free-spectrum refits (\texttt{MCMC}, first row of each model) against those obtained from the train-once NF-seeded free-spectrum refits (\texttt{NF}, second row of each model). Supplementary model-comparison diagnostics---including learned harmonic-mean estimator (HME) Bayes factors for the direct-fit flows and Akaike information criterion (AIC) values---are provided in Appendix~\ref{app:validation}.

\begin{table*}[t]
\caption{Pairwise Bayes factors $\widetilde B_{ij} = \widetilde Z_{\mathcal M_i}/\widetilde Z_{\mathcal M_j}$ across the four physical SGWB models from the ten-pulsar 30-bin free-spectrum refits. Within each model block, the first row (\texttt{MCMC}) reports the refit seeded by the ten-pulsar MCMC free-spectrum chain and the second row (\texttt{NF}) reports the refit seeded by our train-once normalizing-flow free-spectrum chain. Each entry is the ratio of the row model's evidence to that of the column model.}
\label{tab:bf_refit}
\begin{ruledtabular}
\begin{tabular}{lcccc}
Seed / Model & SMBHB & Power law & SIGW box & FOPT \\
\hline
MCMC: SMBHB & $1.0000\pm 0.0000$ & $0.6935\pm 0.2518$ & $1.6291\pm 0.6696$ & $0.4037\pm 0.1452$ \\
NF: SMBHB   & $1.0000\pm 0.0000$ & $0.2706\pm 0.0766$ & $1.3338\pm 0.5490$ & $0.3292\pm 0.0905$ \\
\hline
MCMC: Power law & $1.4420\pm 0.5235$ & $1.0000\pm 0.0000$ & $2.3490\pm 0.5946$ & $0.5822\pm 0.0911$ \\
NF: Power law   & $3.6951\pm 1.0453$ & $1.0000\pm 0.0000$ & $4.9283\pm 1.6273$ & $1.2165\pm 0.1496$ \\
\hline
MCMC: SIGW box & $0.6139\pm 0.2523$ & $0.4257\pm 0.1078$ & $1.0000\pm 0.0000$ & $0.2478\pm 0.0615$ \\
NF: SIGW box   & $0.7498\pm 0.3086$ & $0.2029\pm 0.0670$ & $1.0000\pm 0.0000$ & $0.2468\pm 0.0798$ \\
\hline
MCMC: FOPT & $2.4769\pm 0.8909$ & $1.7177\pm 0.2688$ & $4.0350\pm 1.0019$ & $1.0000\pm 0.0000$ \\
NF: FOPT   & $3.0374\pm 0.8349$ & $0.8220\pm 0.1011$ & $4.0511\pm 1.3099$ & $1.0000\pm 0.0000$ \\
\end{tabular}
\end{ruledtabular}
\end{table*}

As shown in Table~\ref{tab:bf_refit}, the NF-seeded Bayes factors agree well with the MCMC-seeded benchmarks across the tested models. In particular, both methods place all four models in the same weak-to-moderate evidence regime ($\widetilde B_{ij} \sim 1$--$5$ on the standard Jeffreys scale~\cite{Bian:2023dnv,Lai:2025xov}), yield nearly identical Bayes factors for FOPT versus SIGW box ($\widetilde B_{\rm FOPT,SIGW}^{\rm MCMC} = 4.0350\pm 1.0019$ versus $\widetilde B_{\rm FOPT,SIGW}^{\rm NF} = 4.0511\pm 1.3099$), and consistently favor the FOPT and two-parameter power-law models over the fixed-slope SMBHB model and the SIGW-box model. Minor numerical differences between the two most competitive models ($\widetilde B_{\rm FOPT,PL}^{\rm MCMC} = 1.7177\pm 0.2688$ versus $\widetilde B_{\rm FOPT,PL}^{\rm NF} = 0.8220\pm 0.1011$, where both values remain close to unity and indicate indistinguishable evidence although they lie on opposite sides of $\widetilde B_{ij}=1$) reflect finite-sample training variance in the free-spectrum flow combined with the frequency-factorized KDE reconstruction in Eq.~\eqref{eq:refit_main}. Overall, this concordance---together with the posterior comparisons in Figs.~\ref{fig:posterior_simple}--\ref{fig:posterior_complex} and the Hellinger distances in Table~\ref{tab:hellinger_summary}---demonstrates that a single trained free-spectrum normalizing flow can be reused for rapid multi-model SGWB inference and model comparison without model-specific retraining.

\section{Computational scaling and multi-model runtime}
\label{sec:runtime}

\begin{figure*}[t]
\centering
\includegraphics[width=0.47\textwidth]{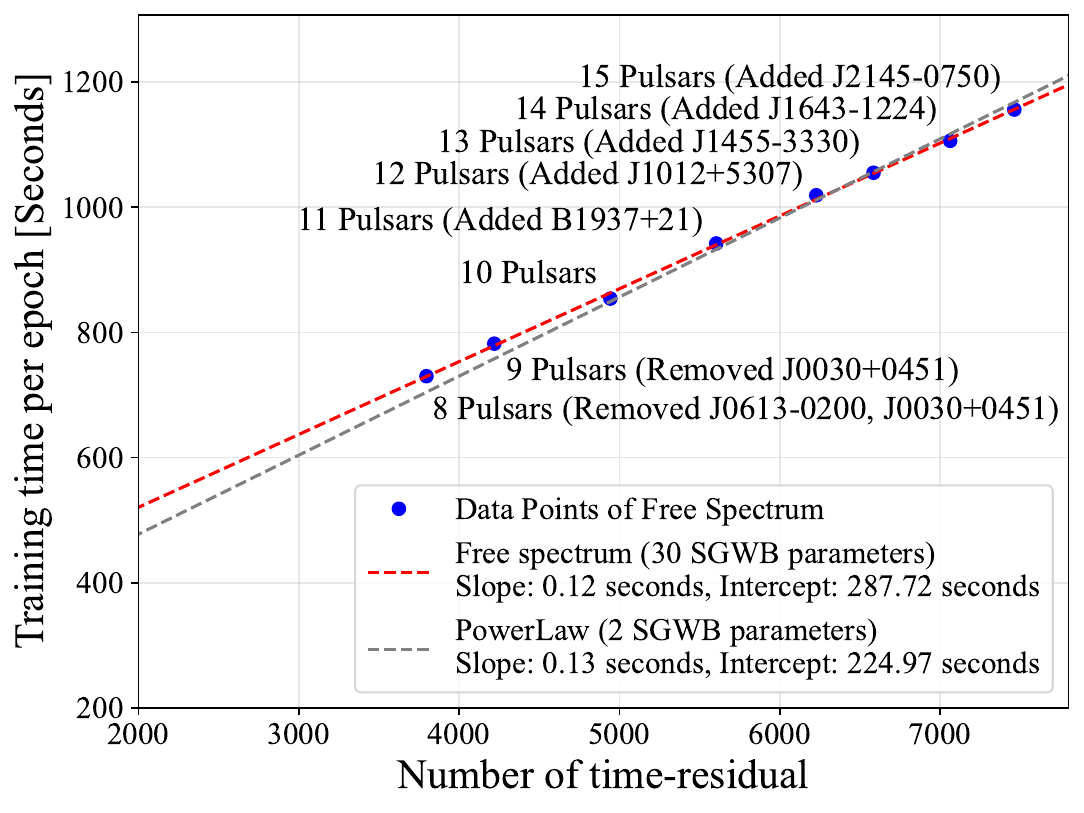}
\hfill
\includegraphics[width=0.50\textwidth]{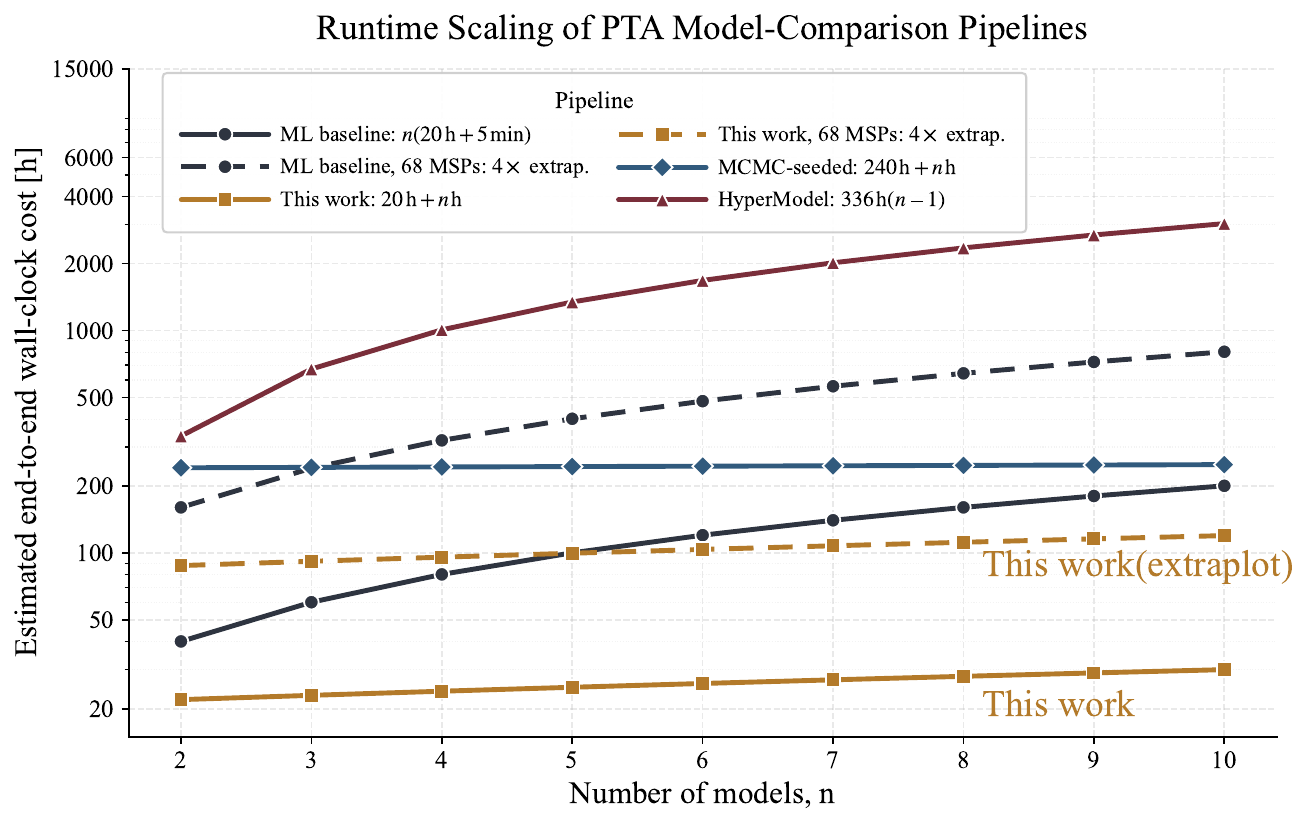}
\caption{
Computational scaling of the normalizing-flow framework. Left: measured training time per epoch versus the total number of timing residuals $N_{\rm res}$ across $8 \le N_{\rm psr} \le 15$, showing linear fits for the 30-parameter free-spectrum flow (red dashed line, Eq.~\eqref{eq:epoch_scaling_fs}) and the two-parameter power-law flow (gray dashed line, Eq.~\eqref{eq:epoch_scaling_pl}~\cite{Lai:2025xov}). Right: estimated end-to-end wall-clock runtime as a function of the number $n$ of physical SGWB models analyzed across the four inference pipelines in Fig.~\ref{fig:pipeline_comparison} (dashed 68-pulsar curves indicate illustrative $4\times$ linear extrapolations).
}
\label{fig:runtime_main}
\end{figure*}

To test the computational scalability of the free-spectrum normalizing flow, we measure the training time per epoch across pulsar subsets of size $N_{\rm psr}=(8,9,10,11,12,13,14,15)$, corresponding to total timing-residual counts $N_{\rm res}=(3797, 4220, 4944, 5604, 6228, 6585, 7063, 7463)$\footnote{In the scaling experiment of Fig.~\ref{fig:runtime_main}, the 8- and 9-pulsar configurations remove J0613$-$0200 and/or J0030+0451 from our ten-pulsar benchmark (Table~\ref{tab:pulsars}), whereas the 11- through 15-pulsar configurations successively add B1937+21, J1012+5307, J1455$-$3330, J1643$-$1224, and J2145$-$0750.}. As shown in the left panel of Fig.~\ref{fig:runtime_main}, linear fits over this range yield
\begin{align}
t_{\rm epoch}^{\rm FS}
&\simeq (0.12\,N_{\rm res}+287.72)\,\mathrm{s},
\label{eq:epoch_scaling_fs}
\\
t_{\rm epoch}^{\rm PL}
&\simeq (0.13\,N_{\rm res}+224.97)\,\mathrm{s},
\label{eq:epoch_scaling_pl}
\end{align}
for the 30-parameter free-spectrum flow and the two-parameter power-law flow~\cite{Lai:2025xov}, respectively\footnote{The nearly identical slopes ($0.12\,\mathrm{s}$ versus $0.13\,\mathrm{s}$ per residual per epoch, indistinguishable within run-to-run timing fluctuations) reflect the average time required by the LSTM context network to process each timing residual, which depends on $N_{\rm res}$ but is independent of the SGWB parameter dimension $d_{\mathcal M}$. Conversely, increasing the SGWB dimension from $d_{\mathcal M}=2$ to $d_{\rm FS}=30$ (total dimension $D_{\mathcal M}$ from $22$ to $50$) affects only the downstream spline flow layers and file I/O, contributing a modest $N_{\rm res}$-independent offset to the intercept ($287.72\,\mathrm{s}$ versus $224.97\,\mathrm{s}$).}. For our ten-pulsar benchmark ($N_{\rm res}=4944$), Eqs.~\eqref{eq:epoch_scaling_fs} and \eqref{eq:epoch_scaling_pl} yield $t_{\rm epoch}^{\rm FS}\simeq 881\,\mathrm{s}\simeq 14.7\,\mathrm{min}$ and $t_{\rm epoch}^{\rm PL}\simeq 868\,\mathrm{s}\simeq 14.5\,\mathrm{min}$---a difference of less than $2\%$ despite a fifteen-fold increase in the number of SGWB parameters.

Comparing the end-to-end wall-clock runtime required to analyze $n$ physical SGWB models across the four inference paths summarized in Table~\ref{tab:fourpaths} and Fig.~\ref{fig:pipeline_comparison} (right panel of Fig.~\ref{fig:runtime_main}) yields
\begin{align}
T_{\rm direct\mbox{-}fit\,NF}(n)
&\simeq n\,(20\,\mathrm{h}+5\,\mathrm{min}),
\label{eq:time_direct_nf}
\\
T_{\rm refit\,NF}(n)
&\simeq 20\,\mathrm{h}+n\,(1\,\mathrm{h}),
\label{eq:time_refit_nf}
\\
T_{\rm refit\,MCMC}(n)
&\simeq 240\,\mathrm{h}+n\,(1\,\mathrm{h}),
\label{eq:time_refit_mcmc}
\\
T_{\rm direct\mbox{-}fit\,MCMC}(n)
&\simeq 336\,\mathrm{h}\,(n-1),
\label{eq:time_direct_mcmc}
\end{align}
where $75$--$100$ epochs of normalizing-flow training are quoted nominally as $\sim 20\,\mathrm{h}$ in our workflow accounting and each downstream \ceffyl\ refit takes $\sim 0.5$--$1\,\mathrm{h}$. Because direct-fit flows (\texttt{ML-NF}) repeat the $\sim 20\,\mathrm{h}$ training stage for every new physical spectrum, our train-once refit pipeline (\texttt{ML-NF-fs}) becomes faster already for $n \ge 2$, reducing the total neural runtime from $80.3\,\mathrm{h}$ to $24\,\mathrm{h}$ for $n=4$ models ($3.3\times$ speedup) and from $200.8\,\mathrm{h}$ to $30\,\mathrm{h}$ for $n=10$ models ($6.7\times$ speedup), while achieving nearly an order-of-magnitude reduction relative to the $240\,\mathrm{h}$ upstream MCMC free-spectrum run.

Following Ref.~\cite{Lai:2025xov}, we note two practical caveats regarding these timing comparisons. First, the runtime difference between our ten-pulsar normalizing-flow benchmark and full 68-pulsar MCMC analyses partly reflects the reduced dataset size ($N_{\rm psr}=10$ versus $68$) as well as different computing platforms (\texttt{c1} versus \texttt{c2} in Fig.~\ref{fig:pipeline_comparison})\footnote{In our timing comparisons (Fig.~\ref{fig:pipeline_comparison}), platform \texttt{c1} is an Apple MacBook Pro (M3 Max, 32~GB unified memory) and platform \texttt{c2} is an Intel Xeon 8268 workstation (384~GB RAM).}. Second, while Eqs.~\eqref{eq:epoch_scaling_fs}--\eqref{eq:epoch_scaling_pl} confirm linear scaling over $8 \le N_{\rm psr} \le 15$, measurements over this subset range are not sufficient to guarantee strict linear scaling at full array size ($N_{\rm psr}=68$, $N_{\rm res}=20290$). Because of local computational resource limits, a full 68-pulsar training campaign is left for future work, and the dashed 68-pulsar curves in Fig.~\ref{fig:runtime_main} should be regarded as preliminary linear extrapolations.

\section{Summary}
\label{sec:summary}

In this work, we have developed and validated a ``train-once, refit-many'' normalizing-flow framework (\texttt{ML-NF-fs}) for rapid multi-model Bayesian inference of nanohertz SGWBs with pulsar timing arrays. First, we generalized our previous PTA normalizing-flow architecture~\cite{Lai:2025xov} from a fixed two-parameter SGWB interface to dynamically configured multi-parameter source models ($d_{\mathcal M}=1,2,3,4,$ and $30$, corresponding to total target dimensions $D_{\mathcal M}=21,22,23,24,$ and $50$ when jointly inferring $20$ intrinsic red-noise parameters for ten NANOGrav 15-year pulsars). Second, by training the 50-dimensional free-spectrum normalizing flow once and passing its 30 marginalized frequency-bin posteriors to \ceffyl\ for KDE likelihood reconstruction, we refitted four representative physical SGWB spectra---canonical SMBHB ($d_{\mathcal M}=1$), power law ($d_{\mathcal M}=2$), SIGW box ($d_{\mathcal M}=3$), and sound-wave FOPT ($d_{\mathcal M}=4$)---without model-specific network retraining.

The learned free-spectrum posterior agrees well with the corresponding ten-pulsar MCMC free-spectrum benchmark ($\overline H_{\rm 10P}=0.2569$), and the resulting physical-model refits recover posterior distributions and pairwise Bayes factors consistent with those from MCMC-seeded free-spectrum refits. Furthermore, because the per-epoch training time scales nearly linearly with the number of timing residuals ($0.12\,\mathrm{s}$ per residual per epoch) and is virtually unchanged between $2$ and $30$ SGWB parameters, sharing a single upstream free-spectrum training stage substantially reduces the computational cost of multi-model SGWB exploration. This framework provides a practical and reusable approach for screening candidate astrophysical and cosmological SGWB models in current and future PTA datasets.

\begin{acknowledgments}
C.~L.\ is supported by the National Natural Science Foundation of China (NSFC) under Grants No.~11963005, No.~11603018, and No.~11847301; by the Yunnan Provincial Foundation under Grants No.~202401AT070459, No.~2019FY003005, and No.~2016FD006; by the Young and Middle-Aged Academic and Technical Leaders in Yunnan Province Program; by the Yunnan Provincial High-Level Talent Training Support Plan Youth Top Program; by the Yunnan University Donglu Talent Young Scholar Program; and by the Fundamental Research Funds for the Central Universities under Grant No.~2019CDJDWL0005.
\end{acknowledgments}

\section*{Data and code availability}
The NANOGrav 15-year wideband pulsar timing data and free-spectrum KDE representations used in this study are publicly available~\cite{NG15WBZenodo,the_nanograv_collaboration_2023_10344086}, and training data conventions follow Ref.~\cite{TrainingData}. Our code extends \texttt{PTAflow}~\cite{PTAflow} using \texttt{nflows}~\cite{nflows}, \texttt{ENTERPRISE}~\cite{enterprise}, \ceffyl~\cite{ceffyl}, and \texttt{PTMCMCSampler}~\cite{justin_ellis_2017_1037579}.

\appendix

\section{Ten-pulsar NG15 dataset and simulator implementation}
\label{app:simulator}

The ten-pulsar NANOGrav 15-year (NG15) wideband benchmark analyzed in this work contains $N_{\rm res}=4944$ timing residuals spanning $T_{\rm obs}\simeq 15.8~{\rm yr}$~\cite{NG15WBZenodo,NANOGrav:2023hde}. We process the raw \texttt{.par} and \texttt{.tim} files with \texttt{ENTERPRISE}~\cite{enterprise} to extract the observing epochs, pulsar sky positions, observed timing residuals, and mean TOA measurement uncertainties $\sigma_I$. Table~\ref{tab:pulsars} lists the ten selected pulsars, their timing-residual counts (\texttt{ntoalist}), and the white-noise standard deviations $\sigma_I$ used in Eq.~\eqref{eq:residual_main}. In our forward simulator (\texttt{micropta\_PL.py} for the parametric SGWB models with $N_f=14$ and \texttt{micropta\_free.py} for the free-spectrum model with $N_f=30$), the discrete Fourier coefficient variance in Eq.~\eqref{eq:app_residual_generic} is evaluated from the one-sided PSD $S_{IJ}(f_k)$ via the amplitude scaling \texttt{np.sqrt(psd * Delta\_f * yrtos)}.

\begin{table}[t]
\caption{
Selected pulsars, timing-residual counts, and mean TOA uncertainties
$\sigma_I$ for the ten-pulsar NG15 wideband benchmark.
}
\label{tab:pulsars}
\begin{ruledtabular}
\begin{tabular}{lrr}
Pulsar & Residuals & Mean uncertainty $\sigma_I$ (ns) \\
\hline
J0030+0451 & 724 & 685.7 \\
J0613$-$0200 & 423 & 276.0 \\
J1600$-$3053 & 481 & 241.7 \\
J1744$-$1134 & 433 & 236.3 \\
J1909$-$3744 & 833 & 95.4 \\
J1910+1256 & 216 & 442.1 \\
J1918$-$0642 & 487 & 543.2 \\
J1944+0907 & 180 & 664.4 \\
J2043+1711 & 459 & 251.4 \\
J2317+1439 & 708 & 303.6 \\
\hline
Total & 4944 & --- \\
\end{tabular}
\end{ruledtabular}
\end{table}

\section{Normalizing-flow implementation and training workflow}
\label{app:nf_training}

\begin{figure*}[t]
\centering
\includegraphics[width=0.74\textwidth]{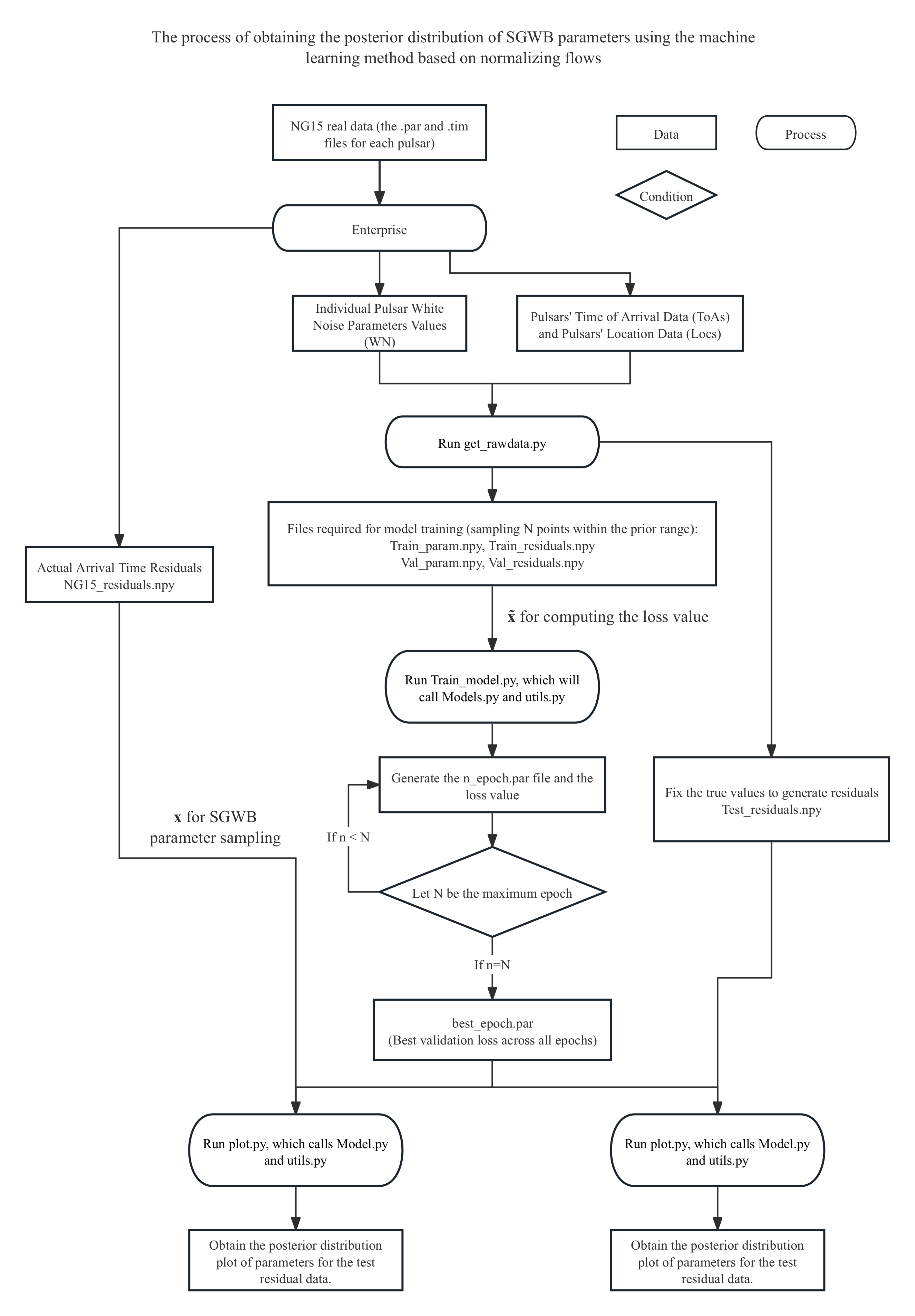}
\caption{
Detailed implementation workflow for simulation generation (\texttt{get\_rawdata.py}), conditional normalizing-flow training and minimum-validation-loss checkpoint selection (\texttt{Train\_model.py}, \texttt{best\_epoch.par}), and downstream posterior sampling (\texttt{plot.py}) conditioned on either held-out simulated test residuals (\texttt{Test\_residuals.npy}) or the observed NG15 timing residuals (\texttt{NG15\_residuals.npy}) (cf.\ Fig.~11 of Ref.~\cite{Lai:2025xov}).
}
\label{fig:app_nf_workflow}
\end{figure*}

Table~\ref{tab:app_training} summarizes the complete neural architecture and training configuration implemented in our code (\texttt{free\_spectrum\_config.json}, \texttt{MemmapDataset}, and \texttt{Train\_Model.py}), and Fig.~\ref{fig:app_nf_workflow} illustrates the end-to-end simulation, training, checkpoint-selection, and posterior-sampling workflow (cf.\ Fig.~11 of Ref.~\cite{Lai:2025xov}). Because millisecond-pulsar timing residuals are typically of order $10^{-7}~{\rm s}$ ($\sim 100~{\rm ns}$), each residual is first multiplied by $10^7$ to bring typical inputs to $\mathcal{O}(1)$ for 32-bit floating-point training, and values exceeding a magnitude of $1000$ are compressed via a piecewise logarithmic-linear transformation (\texttt{loglin\_transform}) to prevent extreme prior-predictive draws from destabilizing gradients. To condition the spline flow on the $N_{\rm res}=4944$ timing residuals across the ten irregular-length pulsar time series (with per-pulsar residual counts \texttt{ntoalist} listed in Table~\ref{tab:pulsars}), each pulsar sequence is processed by a long short-term memory (LSTM) layer and projected into a fixed 50-dimensional context vector $E_\phi(\bm x)\in\mathbb{R}^{50}$ (\texttt{EmbeddingLayer}). This context vector filters high-frequency white-noise fluctuations into compact low-frequency summary features that condition each of the $n_{\rm blocks}=8$ masked rational-quadratic spline blocks (\texttt{MaskedPiecewiseRQ}).

\begin{table*}[t]
\caption{
Architecture and training configuration of the conditional normalizing flows implemented in this work.
}
\label{tab:app_training}
\begin{ruledtabular}
\begin{tabular}{p{0.34\textwidth}p{0.62\textwidth}}
Item & Configuration \\
\hline
Simulated parameter--residual pairs per model & $N_{\rm sim}=2\times10^5$ \\
Training/validation split & $9:1$ ($N_{\rm train}=1.8\times 10^5$, $N_{\rm val}=2\times 10^4$) \\
Parameter normalization & Linear map from $[\theta_{\min},\theta_{\max}]$ to $[-1,1]$ (Eq.~\eqref{eq:parameter_rescaling}) \\
Residual preprocessing & $\texttt{loglin\_transform}(\bm r \times 10^7, \text{thresh}=1000)$ \\
Context/residual encoder & Pulsar-wise LSTM \texttt{EmbeddingLayer(ntoalist, noutput=50)} ($n_{\rm embedding}=50$) \\
Flow family & Masked piecewise rational-quadratic autoregressive splines (\texttt{MaskedPiecewiseRQ}) + permutations \\
Number of flow transforms & $n_{\rm blocks}=8$ \\
Hidden layers and width per block & $n_{\rm hidden}=2$, $\text{hidden\_size}=200$, $\text{dropout}=0.0$ \\
Base distribution $p_{\rm base}(\bm z)$ & $\texttt{NflowsUniform}(\text{shape}=[D_{\mathcal M}], \text{low}=-1, \text{high}=1)$ \\
Batch size & $256$ \\
Initial learning rate & $\alpha_0 = 10^{-3}$ \\
Learning-rate plateau rule & Multiply by $0.75$ after two non-improving validation epochs \\
Maximum epochs & $75$ epochs for 1--4 parameter models ($\sim 18$--$20~{\rm h}$); $100$ epochs for 30-bin free spectrum ($\sim 24.5~{\rm h}$) \\
Checkpoint selection & Minimum validation loss (\texttt{best\_epoch.par}) \\
Posterior samples & $N_{\rm post}=10^5$ ($\lesssim 5~{\rm min}$ sampling wall time) \\
Numerical precision & \texttt{float32} \\
Software stack & \texttt{Python}, \texttt{PyTorch}, \texttt{nflows}~\cite{nflows}, \texttt{PTAflow}~\cite{PTAflow}, \texttt{ENTERPRISE}~\cite{enterprise}, \ceffyl~\cite{ceffyl} \\
\end{tabular}
\end{ruledtabular}
\end{table*}

\section{Physical SGWB spectra and priors}
\label{app:spectral_templates}

Table~\ref{tab:source_priors} summarizes the sampled parameters and uniform prior intervals for the five SGWB configurations ($d_{\mathcal M}=1,2,3,4,$ and $30$) and the common intrinsic pulsar red-noise parameters. All five training configurations and the ten-pulsar MCMC baseline adopt identical red-noise priors for each pulsar, and the downstream \ceffyl\ refits divide out the identical $\mathcal U(-15,-5)$ free-spectrum prior before applying the physical-model priors in Table~\ref{tab:source_priors}.

\begin{table*}[t]
\caption{
Parameters and prior ranges used for the SGWB spectral models and the common intrinsic
pulsar red-noise parameters. All logarithms are base 10.
}
\label{tab:source_priors}
\begin{ruledtabular}
\begin{tabular}{llll}
Model & Sampled parameter & Interpretation & Prior \\[1mm]
\hline
SMBHB
& $\log_{10}A_{\rm SMBHB}$
& strain amplitude at $f_{\rm yr}$ ($\gamma=13/3$)
& $\mathcal U(-18,-12)$
\\
\hline
Power law
& $\log_{10}A_{\rm PL}$
& strain amplitude at $f_{\rm yr}$
& $\mathcal U(-18,-12)$
\\
& $\gamma$
& spectral index
& $\mathcal U(1,7)$
\\
\hline
SIGW box
& $\log_{10}A_{\mathcal R}$
& curvature-spectrum amplitude
& $\mathcal U(-3,1)$
\\
& $\log_{10}(f_{\min}/{\rm Hz})$
& lower cutoff frequency
& $\mathcal U(-11,-5)$
\\
& $\log_{10}(f_{\max}/{\rm Hz})$
& upper cutoff frequency
& $\mathcal U(-11,-5)$
\\
\hline
FOPT
& $\beta/H_*$
& dimensionless inverse phase-transition duration
& $\mathcal U(5,70)$
\\
& $T_*$ [GeV]
& phase-transition temperature
& $\mathcal U(0.01,1.6)$
\\
& $\alpha_{\rm PT}$
& phase-transition strength
& $\mathcal U(0,1)$
\\
& $v_b$
& bubble-wall velocity
& $\mathcal U(0.9,1)$
\\
\hline
Free spectrum
& $\log_{10}(\rho_k/{\rm s})$
& residual amplitude in frequency bin $k$
& $\mathcal U(-15,-5)$
\\
& $k$
& Fourier frequency-bin index ($f_k=k/T_{\rm obs}$)
& $1,\ldots,30$
\\
\hline
All models
& $\log_{10}A_{{\rm RN},I}$
& intrinsic pulsar red-noise amplitude ($I=1,\ldots,10$)
& $\mathcal U(-19,-13)$
\\
& $\gamma_{{\rm RN},I}$
& intrinsic pulsar red-noise spectral index ($I=1,\ldots,10$)
& $\mathcal U(1,7)$
\end{tabular}
\end{ruledtabular}
\end{table*}

\subsection{Power law and canonical SMBHB spectrum}

For the generic two-parameter power-law (PL) model, the characteristic strain is parameterized as $h_c(f) = A_{\rm PL}(f/f_{\rm yr})^{(3-\gamma)/2}$ with reference frequency $f_{\rm yr}=1~{\rm yr}^{-1}$~\cite{Hobbs:2009yn,Goncharov:2020krd}, corresponding to the fractional gravitational-wave energy-density spectrum
\begin{equation}
\Omega_{\rm GW}^{\rm PL}(f)h^2
=
A_{\rm PL}^{2}
\frac{2\pi^2}{3H_{100}^2}
f^{5-\gamma}
f_{\rm yr}^{\gamma-3},
\label{eq:app_powerlaw}
\end{equation}
with $\boldsymbol{\vartheta}_{\rm PL}=(\log_{10}A_{\rm PL},\gamma)$. The one-parameter canonical SMBHB benchmark describes a population of circular supermassive black-hole binaries whose orbital evolution in the PTA band is driven purely by gravitational-wave emission, fixing $\gamma=13/3$ and leaving $\boldsymbol{\vartheta}_{\rm SMBHB}=(\log_{10}A_{\rm SMBHB})$~\cite{Quinlan:1996vp,Phinney:2001di,Jaffe:2002rt,Wyithe:2002ep}.

\subsection{SIGW box spectrum}

For the three-parameter scalar-induced gravitational-wave (SIGW-box) model, we consider an enhanced top-hat primordial curvature power spectrum $\mathcal P_{\mathcal R}(k) = A_{\mathcal R}\Theta(\ln k_{\max}-\ln k)\Theta(\ln k-\ln k_{\min})$ with $k_{\min,\max}=2\pi f_{\min,\max}$ and $\boldsymbol{\vartheta}_{\rm SIGW}=(\log_{10}A_{\mathcal R},\log_{10}f_{\min},\log_{10}f_{\max})$. The present-day radiation-era induced spectrum is given by~\cite{Kohri:2018awv,Cai:2018dig,Adshead:2021hnm,Yuan:2020iwf,Ferrante:2022mui}
\begin{align}
\Omega_{\rm GW}^{\rm SIGW}(f)h^2
={}&
\frac{\Omega_{\rm rad}h^2}{12}
\left(\frac{g_0}{g_*}\right)^{1/3}
\int_0^\infty\dd v
\int_{|1-v|}^{1+v}\dd u
\nonumber\\
&\times
\left[\frac{4v^2-(1+v^2-u^2)^2}{4uv}\right]^2
\nonumber\\
&\times
\mathcal P_{\mathcal R}(2\pi f u)
\mathcal P_{\mathcal R}(2\pi f v)
\,\overline{I^2(u,v)},
\label{eq:app_sigw}
\end{align}
where $\Omega_{\rm rad}h^2$ is the present-day radiation energy-density fraction, $g_0$ and $g_*$ denote the effective numbers of relativistic degrees of freedom today and at gravitational-wave production, respectively, and $\overline{I^2(u,v)}$ is the oscillation-averaged radiation-era transfer kernel~\cite{Kohri:2018awv},
\begin{align}
\overline{I^2(u,v)}
={}&
\frac{1}{2}
\left[\frac{3(u^2+v^2-3)}{4u^3v^3}\right]^2
\nonumber\\
&\times
\Bigg\{
\left[
-4uv+(u^2+v^2-3)\ln\left|\frac{3-(u+v)^2}{3-(u-v)^2}\right|
\right]^2
\nonumber\\
&\qquad+
\pi^2(u^2+v^2-3)^2\Theta(u+v-\sqrt{3})
\Bigg\}.
\end{align}

\subsection{First-order phase-transition spectrum}

For the four-parameter cosmological first-order phase-transition (FOPT) model, the sound-wave gravitational-wave spectrum is given by~\cite{Caprini:2015zlo,Hirose:2023bvl,Zhou:2020ojf,Bian:2023dnv}
\begin{align}
\Omega_{\rm GW}^{\rm FOPT}(f)h^2
={}&
2.65\times10^{-6}
\left(H_*\tau_{\rm sw}\right)
\left(\frac{\beta}{H_*}\right)^{-1}
v_b
\nonumber\\
&\times
\left(\frac{\kappa_v\alpha_{\rm PT}}{1+\alpha_{\rm PT}}\right)^2
\left(\frac{g_*}{100}\right)^{-1/3}
\nonumber\\
&\times
\left(\frac{f}{f_{\rm sw}}\right)^3
\left[\frac{7}{4+3(f/f_{\rm sw})^2}\right]^{7/2},
\label{eq:app_fopt}
\end{align}
with peak frequency
\begin{equation}
f_{\rm sw}
=
1.9\times10^{-5}\,{\rm Hz}\,
\frac{\beta/H_*}{v_b}
\left(\frac{T_*}{100\,{\rm GeV}}\right)
\left(\frac{g_*}{100}\right)^{1/6},
\label{eq:app_fopt_peak}
\end{equation}
where $\boldsymbol{\vartheta}_{\rm FOPT}=(\beta/H_*,T_*,\alpha_{\rm PT},v_b)$ comprises the dimensionless inverse duration $\beta/H_*$, the transition temperature $T_*$, the latent-heat strength parameter $\alpha_{\rm PT}$, and the bubble-wall velocity $v_b$, while $\tau_{\rm sw} = \min[H_*^{-1}, R_s/U_f]$ is the sound-wave lifetime, $\kappa_v$ is the sound-wave efficiency factor, and $g_*$ is the effective number of relativistic degrees of freedom at the phase transition.

\section{Supplementary evidence and information-criterion diagnostics}
\label{app:validation}

In addition to the ten-pulsar 30-bin free-spectrum-refit Bayes factors presented in Table~\ref{tab:bf_refit}, we record here two supplementary model-comparison diagnostics from our benchmark campaign.

First, for the separately trained direct-fit normalizing flows (\texttt{ML-NF}), we evaluate marginal likelihoods using the learned harmonic-mean estimator (HME)~\cite{harmonic,Lai:2025xov},
\begin{equation}
\widehat{Z}_{\mathcal M}^{-1}
=
\frac{1}{N_{\rm post}}
\sum_{\ell=1}^{N_{\rm post}}
\frac{
\varphi(\boldsymbol{\vartheta}_{\mathcal M,\ell})
}{
\mathcal L(D\mid\boldsymbol{\vartheta}_{\mathcal M,\ell},\mathcal M)\,
\pi_{\mathcal M}(\boldsymbol{\vartheta}_{\mathcal M,\ell})
},
\label{eq:app_hme}
\end{equation}
where $\{\boldsymbol{\vartheta}_{\mathcal M,\ell}\}_{\ell=1}^{N_{\rm post}}$ are posterior samples and $\varphi(\boldsymbol{\vartheta}_{\mathcal M})$ is a learned normalized target density concentrated within the posterior support to stabilize the variance of the classical harmonic-mean estimator. Table~\ref{tab:app_direct_bf} compares the resulting 10-pulsar direct-flow HME Bayes factors against 68-pulsar free-spectrum nested-sampling reference values, providing a qualitative consistency check of the relative model ranking across the power-law, SIGW-box, and FOPT models.

\begin{table*}[t]
\caption{
Supplementary Bayes factors comparing 68-pulsar free-spectrum nested sampling
against 10-pulsar direct \texttt{ML-NF} evaluated with the learned
harmonic-mean estimator (HME)~\cite{harmonic}. Each entry is the evidence of the row model divided by that of the column model.
}
\label{tab:app_direct_bf}
\begin{ruledtabular}
\begin{tabular}{lccc}
Method / Model & Power law & SIGW box & FOPT \\
\hline
MCMC (68P): Power law & $1.0000\pm0.0000$ & $1.1309\pm0.3874$ & $11.8580\pm2.4112$ \\
ML--NF (10P HME): Power law & $1.0000\pm0.0000$ & $1.0419\pm0.0179$ & $16.7936\pm0.2375$ \\
\hline
MCMC (68P): SIGW box & $0.8843\pm0.3030$ & $1.0000\pm0.0000$ & $10.4856\pm3.4586$ \\
ML--NF (10P HME): SIGW box & $0.9598\pm0.0165$ & $1.0000\pm0.0000$ & $16.1190\pm0.2773$ \\
\hline
MCMC (68P): FOPT & $0.0843\pm0.0171$ & $0.0954\pm0.0315$ & $1.0000\pm0.0000$ \\
ML--NF (10P HME): FOPT & $0.0595\pm0.0008$ & $0.0620\pm0.0011$ & $1.0000\pm0.0000$ \\
\end{tabular}
\end{ruledtabular}
\end{table*}

Second, as a maximum-likelihood diagnostic that penalizes the number of SGWB source parameters $k=d_{\mathcal M}$, we evaluate the Akaike information criterion,
\begin{equation}
{\rm AIC}
=
-2\ln\mathcal L_{\max} + 2k,
\label{eq:app_aic}
\end{equation}
where $\ln\mathcal L_{\max}$ is the maximum log likelihood extracted from the posterior chain. Table~\ref{tab:app_aic} compares the AIC and $\Delta{\rm AIC}$ values across all four inference paths (\texttt{ML-NF-fs}, \texttt{MCMC 10P}, direct \texttt{ML-NF}, and \texttt{MCMC 68P}). In all cases, the two-parameter power law achieves the lowest AIC, followed by SMBHB and SIGW box, with the four-parameter FOPT model receiving the largest parameter-count penalty.

\begin{table*}[t]
\caption{
AIC values from the ten-pulsar 30-bin free-spectrum refits (\texttt{NF--fs}
vs.\ \texttt{10P MCMC--fs}) and from the direct 10P \texttt{ML-NF} vs.\ 68P MCMC
chains. $\Delta{\rm AIC}$ is measured from the minimum AIC within each method.
}
\label{tab:app_aic}
\begin{ruledtabular}
\begin{tabular}{lccccccccc}
Model & $k$ & AIC (NF--fs) & $\Delta$AIC & AIC (10P MCMC--fs) & $\Delta$AIC & AIC (Direct ML--NF) & $\Delta$AIC & AIC (68P MCMC) & $\Delta$AIC \\
\hline
Power law & 2 & 190.65 & 0.00 & 190.33 & 0.00 & 218.71 & 0.00 & 211.54 & 0.00 \\
SMBHB & 1 & 195.27 & $+4.62$ & 190.80 & $+0.47$ & 223.39 & $+4.68$ & 219.81 & $+8.27$ \\
SIGW box & 3 & 194.05 & $+3.40$ & 192.31 & $+1.97$ & 223.02 & $+4.31$ & 213.04 & $+1.50$ \\
FOPT & 4 & 199.02 & $+8.37$ & 195.70 & $+5.36$ & 228.84 & $+10.13$ & 224.12 & $+12.58$ \\
\end{tabular}
\end{ruledtabular}
\end{table*}

\clearpage
\bibliographystyle{apsrev}
\bibliography{biblio}

\end{document}